\documentclass[aps,prd,reprint,twocolumn,superscriptaddress,floatfix,preprintnumbers,nofootinbib,preprintnumbers]{revtex4-2}

\usepackage{graphicx, amsmath, amsfonts, amssymb, amsthm, xr}
\usepackage{epsfig,amsmath,amssymb,color,dsfont,upgreek,physics}
\usepackage{mathrsfs}
\usepackage{braket}
\usepackage{mathtools}
\usepackage{comment}
\usepackage{bbold}
\usepackage{float}
\usepackage[caption=false]{subfig}
\usepackage[bookmarks=true,colorlinks,linkcolor=OrangeRed,urlcolor=NavyBlue,citecolor=RoyalBlue]{hyperref}
\usepackage[capitalize]{cleveref}
\usepackage[dvipsnames]{xcolor}
\usepackage{orcidlink}
\usepackage{ytableau}
\usepackage{placeins}

\newenvironment{sixj}{\biggl\{\begin{array}{ccc}}{\end{array}\biggr\}}

\usepackage[normalem]{ulem}
\usepackage{standalone}
\usepackage{tikz-3dplot}
\usepackage{tikz}
\usetikzlibrary{3d,perspective,arrows.meta}

\definecolor{color_upper}{HTML}{1E88E5}
\definecolor{color_lower}{HTML}{105EA2}
\definecolor{color_boundary}{HTML}{D81B1B}
\definecolor{color_sub}{HTML}{FFC107}
\definecolor{color_geo}{HTML}{004D40}

\newcommand{\be}{\begin{equation}}
\newcommand{\ee}{\end{equation}}
\newcommand{\ba}{\begin{eqnarray}}
\newcommand{\ea}{\end{eqnarray}}

\newcommand{\irrep}[1]{\mathrm{\textbf{#1}}}
\newcommand{\airrep}[1]{\overline{\mathrm{\textbf{#1}}}}

\usepackage[dvipsnames]{xcolor}

\newcommand{\vertiii}{\vert\kern-0.25ex\vert\kern-0.25ex\vert}

\begin{document}

\title{Subsystem ETH for SU(3) Lattice Gauge Theory on a Plaquette Chain}

\author{David Horn${}^{\orcidlink{0000-0002-6288-4791}}$}
\email{David.Horn@duke.edu}
\affiliation{Institut f\"ur Theoretische Physik, Universit\"at Regensburg, Regensburg, D-93040, Germany}
\affiliation{Department of Physics, Duke University, Durham, 27708-0305, NC, USA}

\author{Clemens Seidl${}^{\orcidlink{0009-0006-9409-7553}}$}
\affiliation{Institut f\"ur Theoretische Physik, Universit\"at Regensburg, Regensburg, D-93040, Germany}
\affiliation{Department of Physics and Arnold Sommerfeld Center for Theoretical Physics (ASC), Ludwig Maximilian University of Munich, 80333 M\"unchen, Germany}
\affiliation{Munich Center for Quantum Science and Technology (MCQST), 80799 M\"unchen, Germany}

\author{Berndt M\"{u}ller${}^{\orcidlink{0000-0003-2468-3996}}$}
\affiliation{Department of Physics, Duke University, Durham, 27708-0305, NC, USA}

\author{Andreas Sch\"{a}fer${}^{\orcidlink{0000-0003-1171-0078}}$}
\affiliation{Institut f\"ur Theoretische Physik, Universit\"at Regensburg, Regensburg, D-93040, Germany}

\author{Xiaojun Yao${}^{\orcidlink{0000-0002-8377-2203}}$}
\affiliation{InQubator for Quantum Simulation, Department of Physics, University of Washington, Seattle, Washington 98195, USA}

\author{Vincent Chen${}^{\orcidlink{0009-0001-3416-5490}}$}
\affiliation{Department of Mathematics, Columbia University, New York, NY 10027, USA}

\date{\today}
\preprint{IQuS@UW-21-142}

\begin{abstract}
We explore the validity of the Eigenstate Thermalization Hypothesis (ETH) for pure \textbf{SU(3)} lattice gauge theory on a linear plaquette chain with periodic boundary conditions. 
Using exact diagonalization, we demonstrate the operator ETH for a Hilbert space of link variables that goes beyond the minimal truncation and includes the irreducible representations $\irrep{1}, \irrep{3}, \airrep{3}, \irrep{6}, \airrep{6},\irrep{8}$. 
We identify the range of coupling constants in which the system shows GOE-like behavior in the eigenvalue spectrum and investigate various ETH signatures at a specific GOE coupling. 
We furthermore present numerical evidence that the gauge theory in the minimal truncation $\irrep{1}, \irrep{3},\airrep{3}$ satisfies the subsystem ETH conditions at a specific GOE coupling, implying the validity of the ETH for all bounded operators supported on that subsystem. 
Our results support the expectation that this non-Abelian gauge theory is a chaotic quantum system fulfilling the (subsystem) ETH.
\end{abstract}

\maketitle

\section{Introduction}

Understanding how thermal behavior emerges from unitary microscopic dynamics is one of the central tasks of quantum information theory and statistical physics. 
In high-energy physics it arises most prominently in relativistic heavy-ion collisions: the created quark-gluon plasma (QGP) hydrodynamizes on remarkably short time scales
\cite{heinz2013,romatschke2019,berges2021}.
Explaining how a non-Abelian gauge theory reaches this regime so quickly has been addressed with kinetic theory at weak coupling~\cite{baier2001,kurkela2015}, with holographic duals of strongly coupled supersymmetric gauge theories~\cite{chesler2009,heller2012}, and with classical statistical simulations which established that Yang-Mills theory is chaotic at the classical level~\cite{muller1992,biro1994}. 
Each of these approaches captures part of the physics, but none provides a first-principles quantum description of far from equilibrium dynamics in a strongly coupled gauge theory. 
A microscopic description of such phenomena requires control over real-time dynamics, entanglement transport, and the approach to equilibrium.

Quantum chaos provides the conceptual bridge between microscopic dynamics and macroscopic universality. 
For systems with a classical limit, the Bohigas-Giannoni-Schmit conjecture~\cite{bohigas1984} states that classically chaotic dynamics manifests itself in universal spectral correlations described by random-matrix theory (RMT), whereas generic integrable systems display Poissonian level statistics~\cite{berry1977,berry1977a}. 
For quantum many-body systems, which in general lack a classical limit, agreement of the local spectral statistics with the appropriate random-matrix ensemble is commonly used as the operational definition of quantum chaos~\cite{guhr1998,dalessio2016}.
For an irreducible symmetry sector the local spectral statistics of a chaotic Hamiltonian are expected to approach those of an appropriate random-matrix ensemble~\cite{santos2010}. 
For a time reversal invariant system, the Gaussian orthogonal ensemble (GOE) is the appropriate benchmark.

While RMT is a diagnostic of spectral chaos, it does not by itself explain why individual many-body eigenstates reproduce thermal physics.
That question is addressed by the eigenstate thermalization hypothesis (ETH)~\cite{deutsch1991,srednicki1994a,dalessio2016,deutsch2018}. 
The ETH posits that the matrix elements of a few-body operator $\mathcal{O}$ in the energy eigenbasis have the form
\begin{equation}
\label{eq:ETHintro}
    \langle E_a|\mathcal{O}|E_b\rangle = \langle \mathcal{O}(\overline E) \rangle_{\rm mc}\,\delta_{ab}
    +e^{-S(\overline E)/2}f_\mathcal{O}(\overline E,\omega)R_{ab},
\end{equation}
where $\overline E=(E_a+E_b)/2$, $\omega=E_a-E_b$, $f_\mathcal{O}(\overline E,\omega)$ is a function closely related to the spectral function associated with the operator $\mathcal{O}$, $S(\overline E)$ is the microcanonical entropy, and $R_{ab}$ is a strongly fluctuating quantity with zero mean and unit variance ($\Tr[R^2]=1$). 
The diagonal part varies smoothly with energy and agrees with the microcanonical expectation value, while off-diagonal matrix elements are suppressed exponentially in the system size. 
Under this ansatz, an individual highly excited energy eigenstate is locally indistinguishable from a typical state in the thermal ensemble, and the long-time expectation value of a local observable approaches the corresponding thermal prediction for a broad class of initial states. 

While the ETH has been extensively studied in the context of condensed matter physics, the effect of gauge symmetry is less understood. 
Gauss's law constrains the physical Hilbert space, and it is known that in Abelian and discrete lattice gauge theories (LGTs) local constraints can lead to violations of ergodicity, which can show up as quantum many-body scars~\cite{banerjee2021,aramthottil2022,Halimeh:2022rwu,Desaules:2022ibp,Sau:2023clm} or disorder-free localization~\cite{brenes2018}. 
Chaotic behavior in non-Abelian theories must therefore be established, not assumed. 
For (2+1)-dimensional SU(2) LGT, the ETH has been verified on plaquette chains and honeycomb lattices~\cite{yao2023,ebner2024c}. Eigenstate entanglement~\cite{ebner2024a,ebner2024b}, spectral form factor, and non-stabilizerness dynamics~\cite{ebner2025} have been studied in the same setting. 
Recently, (3+1)-dimensional SU(2) LGT has also been studied~\cite{illa2025,li2026}.

The gauge group of the only unbroken gauge theory realized in nature, QCD, is SU(3). 
Hamiltonian formulations of SU(3) LGT in the electric multiplet basis have been developed primarily with quantum simulation in mind~\cite{ciavarella2021,ciavarella2022,ciavarella2024a}. 
In contrast to SU(2), SU(3) has complex representations, where the fundamental and antifundamental representations, $\irrep{3}$ and $\airrep{3}$, are inequivalent, and charge conjugation acts as an additional discrete symmetry.
Furthermore, already in the minimal truncation $(\irrep{1},\irrep{3},\airrep{3})$ the coupling $\irrep{3}\otimes \irrep{3}\to\airrep{3}$ permits flux junctions at the trivalent vertices of a plaquette chain, a feature without counterpart in the minimally truncated SU(2) chain. 
Whether all chaotic properties found for SU(2) persist for SU(3) is an open question.
While previous works have already established some results for SU(3)~\cite{ciavarella2021,chen2026b,horn2026a}, the purpose of this article is to take a significant step toward answering whether these chaotic properties and the ETH found also for SU(2) hold for SU(3).

The ETH in the form of Eq.~\eqref{eq:ETHintro} constrains matrix elements of selected few-body operators. 
Dymarsky, Lashkari, and Liu~\cite{dymarsky2018a} proposed a stronger formulation in terms of the reduced density matrix $\rho_a^A=\mathrm{Tr}_{\overline A}|E_a\rangle\langle E_a|$ of a spatial subsystem $A$ that is smaller than its complement $\overline A$.
It asserts that, for eigenstates in a narrow energy window, there exists a universal reduced density matrix $\rho^A(E)$, varying smoothly with energy, such that 
\begin{equation}
\|\rho_a^A-\rho^A(E_a)\| \sim e^{-S(E_a)/2},
\end{equation} 
and that the ``off-diagonal'' matrices $\rho_{ab}^A=\textrm{Tr}_{\overline A}|E_a\rangle\langle E_b|$ are suppressed exponentially. 
In this formulation, the ETH is not merely a collection of statements about selected observables: it is a statement that the complete local quantum state is determined, up to exponentially small corrections, by macroscopic conserved quantities.

The implications of the subsystem ETH are correspondingly stronger. 
It guarantees thermal expectation values for every bounded operator supported in $A$, including arbitrary multi-point correlators~\cite{dymarsky2018a} and it constrains the eigenstate entanglement spectrum and entanglement entropies, since these are functionals of $\rho_a^A$~\cite{garrison2018}.
The subsystem ETH, therefore, provides a criterion for local canonical typicality and for the absence of persistent local memory in individual eigenstates. 
Its off-diagonal condition further controls the coherences that enter real-time evolution.
Since subsystem ETH implies ETH for all operators supported on the subsystem, this makes it relevant for equilibration and not only for static expectation values, though subsystem ETH itself does not make any statement about the behavior of the spectral function.
Numerical evidence for the subsystem ETH and its consequences for eigenstate entanglement has so far been obtained mainly for one-dimensional spin chains and related lattice models~\cite{dymarsky2018a,garrison2018,lu2019,khasseh2023} as well as two-dimensional conformal field theories~\cite{lashkari2016,he2017,basu2017}.
In a gauge theory, this is a particularly stringent test: it asks whether a complete set of local physical degrees of freedom, rather than one chosen gauge-invariant operator, exhibits universal thermal behavior.

Here we investigate these questions in pure SU(3) LGT on a periodic plaquette chain. 
We work in the electric-field basis and consider both the minimal truncation containing the representations $(\irrep{1},\irrep{3},\airrep{3})$ and an extended truncation that also includes $(\irrep{6},\airrep{6},\irrep{8})$. 
The lattice admits several discrete symmetries, as well as translation symmetry. 
As for the level statistics, ETH must be tested within irreducible symmetry sectors. 
Otherwise exact degeneracies and symmetry selection rules can be mistaken for non-thermal behavior.
We therefore resolve the remaining lattice symmetries and formulate the tests within a fixed physical symmetry block and momentum sector.
Resolving these symmetries permits a meaningful comparison with RMT and makes exact diagonalization of larger systems possible. 

We first examine spectral statistics and matrix elements of local operators to establish the parameter regime in which the chain displays quantum chaotic behavior and satisfies the conventional ETH. 
We then turn to the reduced density matrices of few-plaquette subsystems in the minimal truncation, testing both the smooth energy dependence of the diagonal reduced density matrices and the suppression of off-diagonal matrices $\rho_{ab}^A=\Tr_{\overline{A}}| E_a \rangle \langle E_b |$. 
Our results provide evidence that the minimally truncated SU(3) chain satisfies the subsystem ETH in the investigated energy and coupling constant window. 
More broadly, they show that non-Abelian LGTs can display not only universal spectral chaos and operator thermalization, but also the stronger form of local state thermalization required for a consistent microscopic account of equilibration. 
In doing so they support the notion that the quark-gluon plasma created in relativistic heavy ion collisions can, indeed, be described as a locally equilibrated system as the experimental evidence suggests.

This paper is organized as follows:
First, in Section~\ref{sec:lattice setup} we introduce the lattice setup (see~\ref{sec:lattice}) and Hamiltonian (see~\ref{sec:KS-Hamiltonian}) being used in this paper.
Furthermore this section gives an overview of the symmetries present in the system as well as how these are handled for the subsystem ETH analysis (see~\ref{sec:symmetry sectors decomposition}).
In Section~\ref{sec:subETH theory} we give a recap of the subsystem ETH conditions, as they are defined in~\cite{dymarsky2018a}, followed by our numerical results in Section~\ref{sec:numerical results}.
The numerical results first show the ETH analysis for the extended ($\irrep{1},\irrep{3},\airrep{3},\irrep{6},\airrep{6},\irrep{8}$) truncation (see~\ref{sec:ETH results}), followed by the subsystem ETH analysis for the minimal truncation (see~\ref{sec:subETH results}).
Our conclusions are found in Section~\ref{sec:conclusion}.

\section{SU(3) Lattice Gauge Theory on the Plaquette Chain}
\label{sec:lattice setup}
\subsection{Truncation Scheme}
\label{sec:lattice}

\begin{figure}
    \centering
    \begin{tikzpicture}[
    >={Stealth[length=3mm]},
    thick,
    scale=1.2]

    \foreach \x in {-1,3}{
        \draw (\x,0) -- (\x+1,0) node[midway, fill=white, inner sep=0pt] {\tikz{\draw[->] (-0.15,0) -- (0.15,0);}};
    }
    \foreach \x in {-1,3}{
        \draw (\x,1) -- (\x+1,1)
            node[midway, fill=white, inner sep=0pt]
            {\tikz{\draw[->] (-0.15,0) -- (0.15,0);}};
    }
    
    \foreach \x in {0,1,2}{
        \draw (\x,0) -- (\x+1,0)
            node[midway, fill=white, inner sep=0pt]
            {\tikz{\draw[->] (-0.15,0) -- (0.15,0);}};
    }
    
    \foreach \x in {0,1,2}{
        \draw (\x,1) -- (\x+1,1)
            node[midway, fill=white, inner sep=0pt]
            {\tikz{\draw[->] (-0.15,0) -- (0.15,0);}};
    }
    
    \foreach \x in {0,1,2,3}{
        \draw (\x,0) -- (\x,1)
            node[midway, fill=white, inner sep=0pt]
            {\tikz{\draw[->] (0,-0.15) -- (0,0.15);}};
    }

    \foreach \x in {0.5,2.5}{
        \draw[dashed, blue, thick] (\x,-0.3) -- (\x,1.3);
    }
    
    \foreach \x in {0,1,2,3}{
        \fill (\x,0) circle (2pt);
        \fill (\x,1) circle (2pt);
    }

\end{tikzpicture}
    \caption{Plaquette chain setup for a chain with $N=4$ plaquettes (assuming periodic boundary conditions). The blue dashed lines show how the system is cut into two subsystems, each containing one plaquette and four shared links.}
    \label{fig:plaquette chain}
\end{figure}
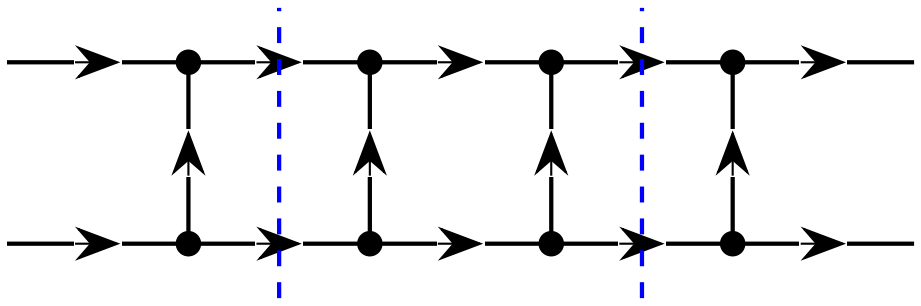

The setup considered in this work is similar to those used in~\cite{ebner2024a,ebner2024b,ebner2024c,ebner2025,vaia2026}. 
Specifically, we consider a trivalent plaquette chain (as shown in Fig.~\ref{fig:plaquette chain}) with periodic boundary conditions. 
We work in the electric basis, in which gauge-invariant states are specified by the irreducible representations (irreps) of SU(3) assigned to the links, supplemented with intertwiner labels at the vertices, when working with higher dimensional irrep truncations\footnote{For the higher irrep truncation considered here, this is done by using an additional multiplicity label for each vertex, since transitions involving an ($\irrep{8},\irrep{8},\irrep{8}$)-vertex admit two independent gauge-invariant intertwiners.}.
This is in contrast to SU(2), where the link representations alone suffice to uniquely specify a gauge-invariant state on a trivalent lattice.
We adopt the global link orientation shown in the figure.
The following analysis will solely focus on pure SU(3) LGT at a fixed irrep truncation.
In~\cite{chen2026b} some aspects of this system were considered for the minimal irrep truncation which includes singlet $\irrep{1}=(0,0)$, triplet $\irrep{3}=(1,0)$ and anti-triplet $\airrep{3}=(0,1)$ (the integer tuples associated with each irrep denote the Dynkin labels $(p,q)$, which uniquely label the SU(3) irreps).
\cite{chen2026b} did not consider aspects of ETH or subsystem ETH, which is the main focus of the present work.
Here we want to use a higher truncation (higher meaning including more irreps), which in addition to the singlet and (anti-)triplet also includes the octet $\irrep{8}=(1,1)$, sextet $\irrep{6}=(2,0)$ and anti-sextet $\airrep{6}=(0,2)$\footnote{We choose this higher truncation instead of an ``intermediate'' one that does not include the (anti-)sextet, since the (anti-)sextet allow for non-trivial multiplicity $6j$-symbols that include the (anti-)triplet, (anti-)sextet and octet. 
Without the \mbox{(anti-)}sextet, the two distinct intertwiner sectors associated with $(\irrep{8},\irrep{8},\irrep{8})$ vertices remain dynamically disconnected when treated as separate basis states.}.

\subsection{KS-Hamiltonian and the Plaquette Operator}
\label{sec:KS-Hamiltonian}
As usual for these setups we use the Kogut-Susskind Hamiltonian~\cite{kogut1975}, which is given by
\begin{equation}
\begin{aligned}
    H &= \frac{ag^2}{2} \sum_{\text{links}}c_i(E_i)^2 + \frac{1}{ag^2} \sum_{\text{plaquettes}}(6 - U_P - U_P^\dagger),\\
    c_i &= \begin{cases}
        1, \text{ vertical links}\\
        \frac{1}{2}, \text{ horizontal links}
    \end{cases}
\end{aligned}
\end{equation}
where $a$ is the lattice spacing and $g$ is the coupling constant.
Compared to the standard Kogut-Susskind Hamiltonian we scale the electric contribution from all horizontal links by a factor of $1/2$, such that locally horizontal and vertical links are treated on equal footing and the contributions of all links to the local energy density of a single plaquette is the same (as would be the case on a truly two dimensional lattice, since there each link is shared by two plaquettes).
The first sum in the Hamiltonian is the electric and the second is the magnetic term with the plaquette operator $U_P$.
In the following we will ignore the constant term in the magnetic part, since it only leads to a constant shift in the energy eigenvalues.

The electric part of the Hamiltonian can simply be computed by summing over the Casimir operators of all links, which for SU(3) can be computed using the Dynkin labels $(p,q)$
\begin{equation}
    \begin{aligned}
        \langle \Psi_j | (E^a)^2 | \Psi_k \rangle &= C_2(p,q) \delta_{jk}\\
        &= \left(\frac{1}{3} (p^2 + q^2 + p q) + p + q \right) \delta_{jk},
    \end{aligned}
\end{equation}
where $\Psi_i$ are the electric basis vectors and all links are locally weighted by a factor of $1/2$ to avoid overcounting the contribution from links that are shared by two plaquettes while locally treating all links on equal footing.

For the magnetic term of the Hamiltonian we need to compute the matrix elements $\langle \psi' | U_P^{(\dagger)} | \psi \rangle$, where $\psi$ is the initial state of the plaquette chain and the prime denotes the final state of the plaquette chain after the application of the plaquette operator (here $\psi$ does not need to be an electric basis state, but can be any state given in the electric basis).
To obtain the matrix element of one plaquette we need to take the product over the contributions from each vertex surrounding the plaquette.
The matrix element at vertex $V_i$ is given by the $6j$-symbol
\begin{equation}
    M_{U_P^{(\dagger)}}(V_i) = \sqrt{d_i d_{i+1}'}
    \begin{sixj}
        \lambda_{c_i} & \lambda_i & \overline\lambda_{i+1} \\
        3 (\overline3) & \lambda'_{i+1} & \lambda'_i
    \end{sixj}_{r_1 r_2 r_3 r_4},
\end{equation}
where $\lambda_{c_i,i,i+1}$ denote the irreps of the initial states of the links of a vertex (where the links' orientation is such that the links surrounding the plaquette point counterclockwise and the external links all point towards the plaquette; see Fig.~2 in \cite{chen2026b}), the primes denote the corresponding final states and the $r$ indices label the multiplicity of a triad\footnote{These additional indices are necessary when considering higher dimensional irreps like the octet, which in a trivalent vertex can couple to a singlet in more than one way, e.g., $\irrep{8} \otimes \irrep{8} \otimes \irrep{8} = \irrep{1}_{s} \oplus \irrep{1}_{a} \oplus \cdots$. 
We treat the two vertex states $|\irrep{8}\irrep{8}\irrep{8};s\rangle$ (symmetric) and $|\irrep{8}\irrep{8}\irrep{8};a\rangle$ (antisymmetric) as two separate states.} ($r_1: [\lambda_{c_i} \overline\lambda'_{i+1} \lambda'_i]$, $r_2: [\irrep{3}(\airrep{3}) \lambda_i \overline\lambda'_i]$, $r_3: [\airrep{3} (\irrep{3}) \lambda'_{i+1} \overline\lambda_{i+1}]$, $r_4: [\lambda_{c_i} \lambda_i \overline \lambda_{i+1}]$).
For the plaquette operator we use $\irrep{3}$ in the bottom left entry and for $U_P^\dagger$ we use the conjugate irrep $\airrep{3}$.
The values for all $6j$-symbols relevant for this work are given in~\cite{bickerstaff1982}, using the phase conventions explained in~\cite{butler1975}, leading to complex valued $6j$-symbols for higher multiplicity symbols.
It is worth noting here that the application of the plaquette operator for the higher SU(3) truncation leads to superposition states in the electric field basis, different from the minimal truncation (see Section II.A of \cite{ciavarella2021}).

\subsection{Symmetry Sectors Decomposition}
\label{sec:symmetry sectors decomposition}

The SU(3) plaquette chain admits multiple discrete symmetries generated by two mirror symmetries along the horizontal and vertical axes ($H, V$) and charge conjugation symmetry ($C$) where the irrep of each link is converted into its complex conjugated irrep $(p,q)\rightarrow(q,p)$.
Importantly, these symmetry operations not only affect the link states $\lambda_i$, but also the multiplicity labels $r_{1-4}$ by moving the position of the vertices according to the action of $H$ and $V$.
Additionally, we need to consider all compositions of these symmetry operations ($HV=R$, $HC=\overline{H}$, $VC=\overline{V}$, $HVC=\overline{R}$).
Thus taking all electric basis states $| \Psi_i \rangle$ we can construct the fully symmetric block of the Hamiltonian via
\begin{equation}
    | \Psi_i^{+} \rangle = \frac{1}{\mathcal{N}_i}(\mathbb{1} + C + H + V + R + \overline{H} + \overline{V} + \overline{R}) | \Psi_i \rangle,
\end{equation}
where $\mathcal{N}_i$ is a suitable normalization factor.
We consider the fully symmetric symmetry block, since the electric vacuum is trivially part of this block.
The reduction to one symmetry block furthermore allows us to consider larger systems, by reducing the Hilbert space dimension to the dimension of the fully symmetric vacuum block.

Since we are working with a periodic chain we do not only need to consider parity symmetry, but also invariance of the Hamiltonian under translations $T^k$, which is resolved following the procedure outlined in~\cite{sandvik2010}.
Application of the operator $T$ shifts the state of every link to the right by one plaquette. For a periodic lattice with $N$ plaquettes we obviously have $T^N = \mathbb{1}$, which implies that the translation operator has eigenvalues $e^{ik}$, where
\begin{equation}
    k = m \frac{2\pi}{N}, \quad m = 0, \dots, N-1.
\end{equation}
Thus, taking an electric basis state $| \Psi_i \rangle$, we can construct a momentum state as
\begin{equation}
    | \Psi_i(k) \rangle = \frac{1}{\sqrt{N_i}} \sum_{r=0}^{N-1} e^{-ikr} T^r | \Psi_i \rangle,
\end{equation}
where $N_i$ is the smallest number of translations necessary to fulfill $T^{N_i} |\Psi_i\rangle = |\Psi_i\rangle$.
From this we can build an orthogonal basis by taking one electric basis state out of each non-intersecting set $\{|\Psi_i(r)\rangle = T^r|\Psi_i\rangle | r=0, \dots, N-1 \}$ and using it as representative of the momentum eigenstate.
In the following we will work exclusively in the fully symmetric $k=0$ symmetry sector of the Hamiltonian\footnote{This construction analogous to the SU(2) case shown in, e.g.,~\cite{ebner2024c}, stays the same even at higher truncations despite the complex matrix elements in the Hamiltonian, since~\cite{butler1975} note that there exists a phase convention for SU(3) $6j$-symbols where all symbols can be made real, which means that via a change of basis the entries of the Hamiltonian could be made real. 
A system where the Hamiltonian cannot be made real via a suitable basis transformation would not automatically have the same GOE behavior in its symmetry sectors.}.

In addition to this block diagonalization we furthermore need to exclude all electric basis states with a topological flux line, since these can not be generated from the electric vacuum via application of the plaquette operator.
In the state construction we generate electric basis states that satisfy Gauss's law and remove all states with non-zero net triality
\begin{equation}
    t = \left((p + 2q)_\text{top link} + (p + 2q)_\text{bottom link}\right)\mathrm{mod}3,
\end{equation}
where we sum over the top and bottom link of any one of the plaquettes and $p$ and $q$ are again the Dynkin labels of the irreps on these links. It does not matter which of the plaquettes we consider, since we are working with a periodic chain.
All electric basis states with $t \neq 0$ are discarded.

\section{Subsystem ETH}
\label{sec:subETH theory}
As explained in~\cite{dymarsky2018a} the ETH can be made even stronger by introducing the concept of {\it subsystem} ETH. This concept posits the following conditions for a spatial subsystem $A$ spanning less than half of a chaotic many-body system:
\begin{enumerate}
    \item The reduced density matrix $\rho^A_a$ of a subsystem $A$ in the state $|E_a\rangle$ is exponentially close to some universal reduced density matrix $\rho^A(E)$ that has a smooth dependence on $E$, i.e.,
    \begin{equation}
        \label{eq:subETH 1}
        ||\rho^A_a-\rho^A(E_a)|| \sim O\left(\Omega^{-\frac{1}{2}}(E_a)\right),
    \end{equation}
    where $\Omega(E) = e^{S(E)}$ is the density of states of the total system, and $||M|| = \frac{1}{2} {\rm Tr}\sqrt{M^\dagger M}$ is the trace norm.

    \item The density matrix $\rho_{ab}^A=\Tr_{\overline{A}}| E_a \rangle \langle E_b |$ for $E_a \neq E_b$ has exponentially small trace norm, i.e.,
    \begin{equation}
        \label{eq:subETH 2}
        ||\rho_{ab}^A|| \sim O \left( \Omega^{-\frac{1}{2}}(E) \right),
    \end{equation}
    where $E=\frac{1}{2}(E_a + E_b)$.
\end{enumerate}
Here a subsystem $A$ always includes $m$ full plaquettes and the four links that are shared with its complement.
This is shown in Fig.~\ref{fig:plaquette chain}, which depicts a $N=4$ lattice cut into two equally sized $m=1$ subsystems that share four boundary links with each other.
When tracing out the complement $\overline{A}$ to compute $\rho_A$ we use electric basis states.
In the following we will demonstrate the validity of local operator ETH and subsystem ETH for pure SU(3) LGT on a plaquette chain as depicted in Fig.~\ref{fig:plaquette chain}.

\section{Numerical Results}
\label{sec:numerical results}
For the ETH we display results for the extended ($\irrep{1},\irrep{3},\airrep{3},\irrep{6},\airrep{6},\irrep{8}$) truncation (results for the minimal truncation can be found in Appendix~\ref{app:minimal truncation}) and a $N=5$ periodic chain with a Hilbert space dimension of 20219. For the minimal truncation we use $N=13$ with 31390 states.
The results for the subsystem ETH are for a minimally truncated $N \leq 10$ chains, with the shorter chain lengths being necessitated by computational limitations.
All results were obtained at python float precision.

\subsection{ETH}
\label{sec:ETH results}

\begin{figure}
    \centering
    \includegraphics[width=\linewidth]{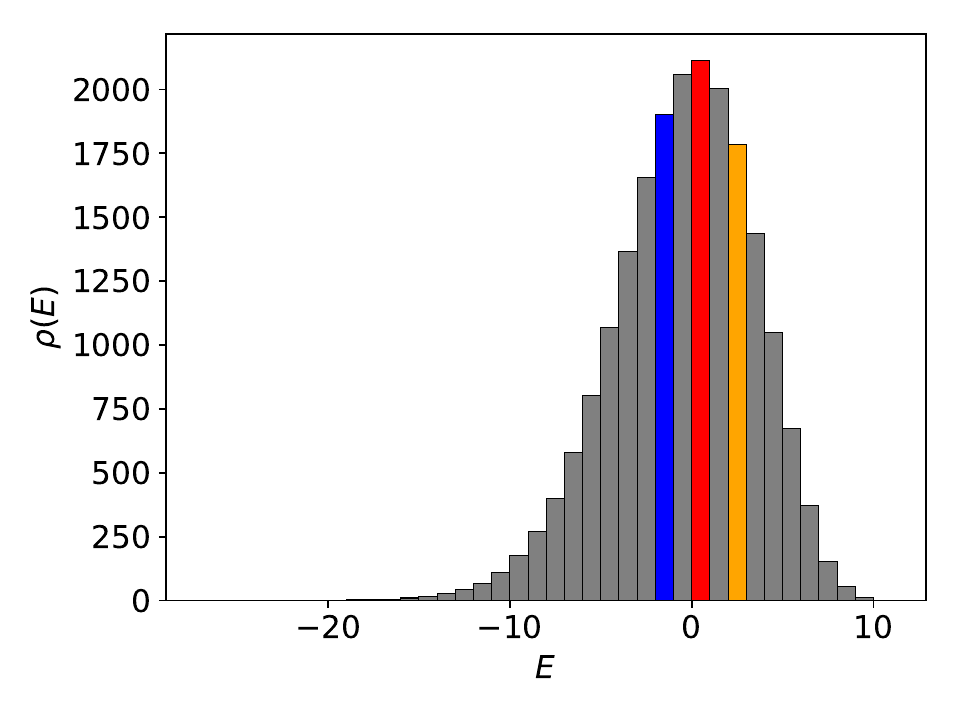}
    \caption{Level density distribution, shifted by the mean energy for the extended ($\irrep{1},\irrep{3},\airrep{3},\irrep{6},\airrep{6},\irrep{8}$) truncation at $N=5$ and $ag^2=0.9$. The colored bins mark the same energy ranges that were used for the analysis in Fig.~\ref{fig:SU3 high trunc E matrix elements}. The energy windows are $-2 < E < -1$ (blue), $0 < E < 1$ (red) and $2 < E <3$ (orange).}
    \label{fig:SU3 high trunc level density}
\end{figure}

For this section we follow the analysis presented in~\cite{ebner2024c} and show that the SU(3) plaquette chain system considered here fulfills the ETH.
We start off with a statistical analysis of the system, for which we first consider the level density shown in Fig.~\ref{fig:SU3 high trunc level density}.
This figure shows the energy windows (as colored bins) that will be used for the statistical analysis of the off-diagonal elements in the following. 
In addition to the level density we also compute the restricted energy gap ratio
\begin{equation}
    0 < r_\alpha = \frac{\min[\delta_\alpha, \delta_{\alpha - 1}]}{\max[\delta_\alpha, \delta_{\alpha - 1}]} \leq 1,
\end{equation}
where $\delta_\alpha = E_{\alpha + 1} - E_\alpha$.
For the distribution of this restricted gap ratio we find good agreement with the GOE prediction. 
The distribution obtained from our numerical calculation is shown in Fig.~\ref{fig:SU3 high trunc gap ratio} in Appendix~\ref{app:Further Results}.
The GOE prediction for this measure can be well approximated by the distribution obtained from $3\times3$ GOE matrices
\begin{equation}
    \label{eq:GOE gap ratio}
    P(r) = \frac{27}{4}\frac{r + r^2}{(1 + r + r^2)^{5/2}},
\end{equation}
with the mean value $\langle r \rangle_\mathrm{GOE} \approx 0.5307$ for large GOE matrices~\cite{atas2013}.
As already shown in~\cite{chen2026b} for the minimal truncation and non-periodic boundary conditions the closeness to GOE in terms of mean restricted gap ratio depends on the  coupling $ag^2$. The system will not show agreement with $\langle r \rangle_\mathrm{GOE}$ for coupling constants $ag^2 \gtrsim 2$.
Here we find similar behavior for the higher truncation and periodic chain (which is shown in Fig.~\ref{fig:SU3 high trunc mean restricted gap ratio} in Appendix~\ref{app:Further Results} for a coupling range of $0.1 \leq ag^2 \leq 5$).
We find close agreement with $\langle r \rangle_\mathrm{GOE}$ for $ag^2 \lesssim 1.5$.

Next we want to investigate the statistics of off-diagonal matrix elements by first considering the matrix elements $| M_{\alpha\beta} | \equiv |\langle \alpha | H_\mathrm{el} | \beta \rangle|$ for all combinations of energy eigenstates that lie in one of the energy windows shown in Fig.~\ref{fig:SU3 high trunc level density} and have an energy difference in the range $0 \leq| \omega| \equiv |E_\alpha - E_\beta| \leq 1$.
This is exemplarily shown in Appendix~\ref{app:Further Results} in Fig.~\ref{fig:SU3 high trunc E matrix elements} for $0.02 < |\omega| \equiv |E_\alpha - E_\beta| < 0.04$ together with a Gaussian distribution fit.
To those energy window histograms we fit a Gaussian of the form
\begin{equation}
    w(|M|) = \sqrt{\frac{2}{\pi\sigma^2}}e^{-|M|^2/(2\sigma^2)}.
\end{equation}

\begin{figure}
    \centering
    \includegraphics[width=\linewidth]{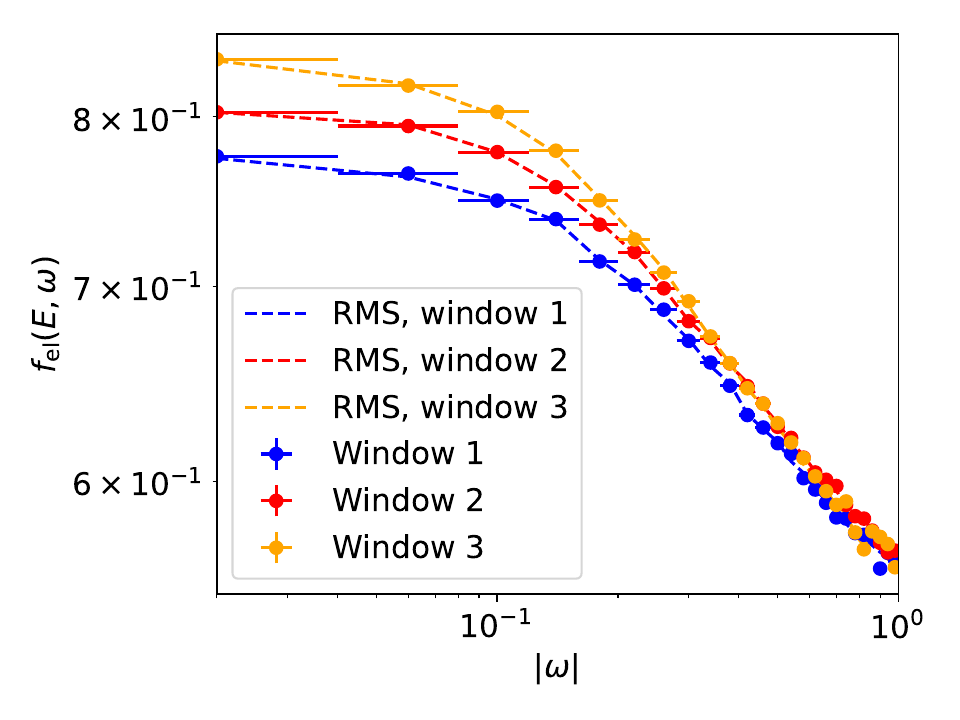}
    \caption{Spectral function $f_\mathrm{el}(E, \omega)$ for the energy bands shown in Fig.~\ref{fig:SU3 high trunc level density} and the $N=5$ extended ($\irrep{1},\irrep{3},\airrep{3},\irrep{6},\airrep{6},\irrep{8}$) truncation case at $ag^2=0.9$.}
    \label{fig:SU3 high trunc spectral function}
\end{figure}

The width of this Gaussian distribution is related to the spectral function $f_\mathrm{el}(E,\omega)$ of the total electric energy operator via
\begin{equation}
    \sigma^2 = \langle |M_{\alpha\beta}|^2 \rangle_{E,\omega} = \frac{f_\mathrm{el}(E,\omega)^2}{\rho(E)},
\end{equation}
due to the ETH relation~\eqref{eq:ETHintro}. Here $\rho(E)$ denotes the level density distribution from Fig.~\ref{fig:SU3 high trunc level density}.
Repeating the above analysis of $w(|M|)$ for multiple energy difference windows $|\omega|$ allows us to compute the spectral function for a range of $0 < |\omega| \leq 1$, which is shown in Fig.~\ref{fig:SU3 high trunc spectral function} together with the second moment matrix elements. 
The data points in this figure are obtained via the Gaussian fit, while the second moments are calculated directly using the distribution of the matrix elements of the operator in question.
Like in the SU(2) case~\cite{ebner2024c} we find a plateau and exponential decrease for small and large $\omega$, respectively.
The exponential decrease verifies that for large enough $\omega$ the operator expectation value is approximately given by $\langle \mathcal{O}(\overline{E})\rangle_\mathrm{mc}$ and that off-diagonal contributions to this expectation value are suppressed exponentially.

Finally, we check whether the off-diagonal matrix elements follow a GOE by computing the second and fourth moments of the projected band matrix obtained by only keeping matrix elements corresponding to an energy difference $\omega(T) = 2\pi / T$ and by computing the expectation value of a single plaquette loop operator.
For the former we define the projected matrix for an operator $\mathcal{O}$ as 
\begin{equation}
    \mathcal{O}_{\alpha\beta}^T = 
    \begin{cases}
        \langle \alpha | \mathcal{O} | \beta \rangle, & |E_\alpha - E_\beta| \leq \omega(T)\\
        0, & |E_\alpha - E_\beta| > \omega(T),
    \end{cases}
\end{equation}
which we then use to compute the GOE measure
\begin{equation}
\label{eq:lambdaT}
    \Lambda^T = \frac{(\Tr[(\mathcal{O}_c^T)^2])^2}{d(\Tr[(\mathcal{O}_c^T)^4])},
\end{equation}
where $\mathcal{O}_c^T$ is the traceless part of $\mathcal{O}^T$ and $d$ is the number of energy eigenstates in the energy window.
For perfect GOE matrices we would expect $\Lambda^T \rightarrow 1/2$ as $T$ becomes large\footnote{The full results for the SU(3) extended ($\irrep{1},\irrep{3},\airrep{3},\irrep{6},\airrep{6},\irrep{8}$) truncation plaquette chain are shown in Fig.~\ref{fig:SU3 high trunc Lambda_T} for $\mathcal{O} \equiv H_\mathrm{el}$, additionally this plot shows a sign randomized version of $\Lambda^T$, where the off-diagonal elements are uniformly sign randomized without violating Hermiticity; the plot shows an average over 500 such randomized matrices.}.
We find that for all energy bands $\Lambda^T$ does not approach a stable value within a time frame to which a significant number of matrix elements contribute.
Initially the sign-randomized measure deviates significantly from the non-randomized one, but already at times $T\gtrsim400$ the two are visually indistinguishable for all energy windows.
Similar to the SU(2) honeycomb lattice results from~\cite{ebner2024c} both $\Lambda^T$ and its sign-randomized version grow beyond the pure GOE expectation of $1/2$.
This does not seem to be a truncation effect, as the minimal truncation gives a similar result (see Fig.~\ref{fig:low Lambda^T}).
It could be an effect that vanishes in the $N\rightarrow\infty$ limit, but as shown in Appendix~\ref{app:minimal truncation} this behavior persists for different system sizes at the minimal truncation.

\begin{figure}
    \centering
    \includegraphics[width=\linewidth]{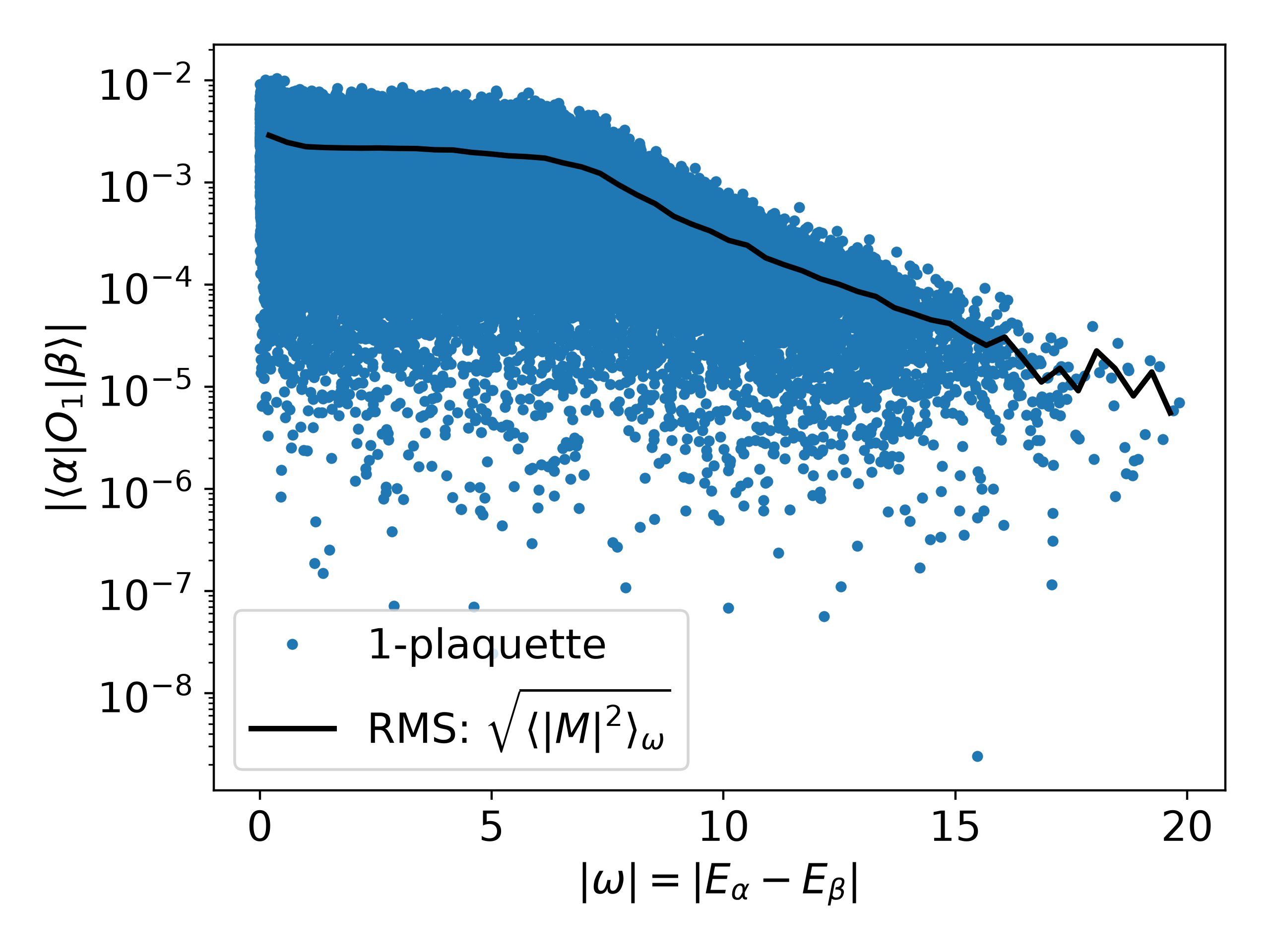}
    \caption{$N=5$ extended ($\irrep{1},\irrep{3},\airrep{3},\irrep{6},\airrep{6},\irrep{8}$) truncation. Single plaquette operator matrix elements $\langle E_a | U_1 | E_b \rangle$ in the ranges $0 < \omega < 20$ and $1.999< E_a + E_b < 2.001$ at a coupling of $ag^2=0.9$.}
    \label{fig:SU3 high trunc single loop}
\end{figure}

For the single-loop operator we use the plaquette operator (in the chosen symmetry block) $\mathcal{O}_1 \equiv U_P$~\cite{muller2023a} and compute $|\langle \alpha | \mathcal{O}_1 | \beta \rangle|$ for all states in the energy shell $1.999 < |E_\alpha + E_\beta| < 2.001$ and find the same plateau and exponential decrease as in~\cite{ebner2024c}, which is shown in Fig.~\ref{fig:SU3 high trunc single loop}.
This confirms the exponential decrease of off-diagonal matrix elements required for the ETH (for the single plaquette operator).

\begin{figure}
    \centering
    \includegraphics[width=\linewidth]{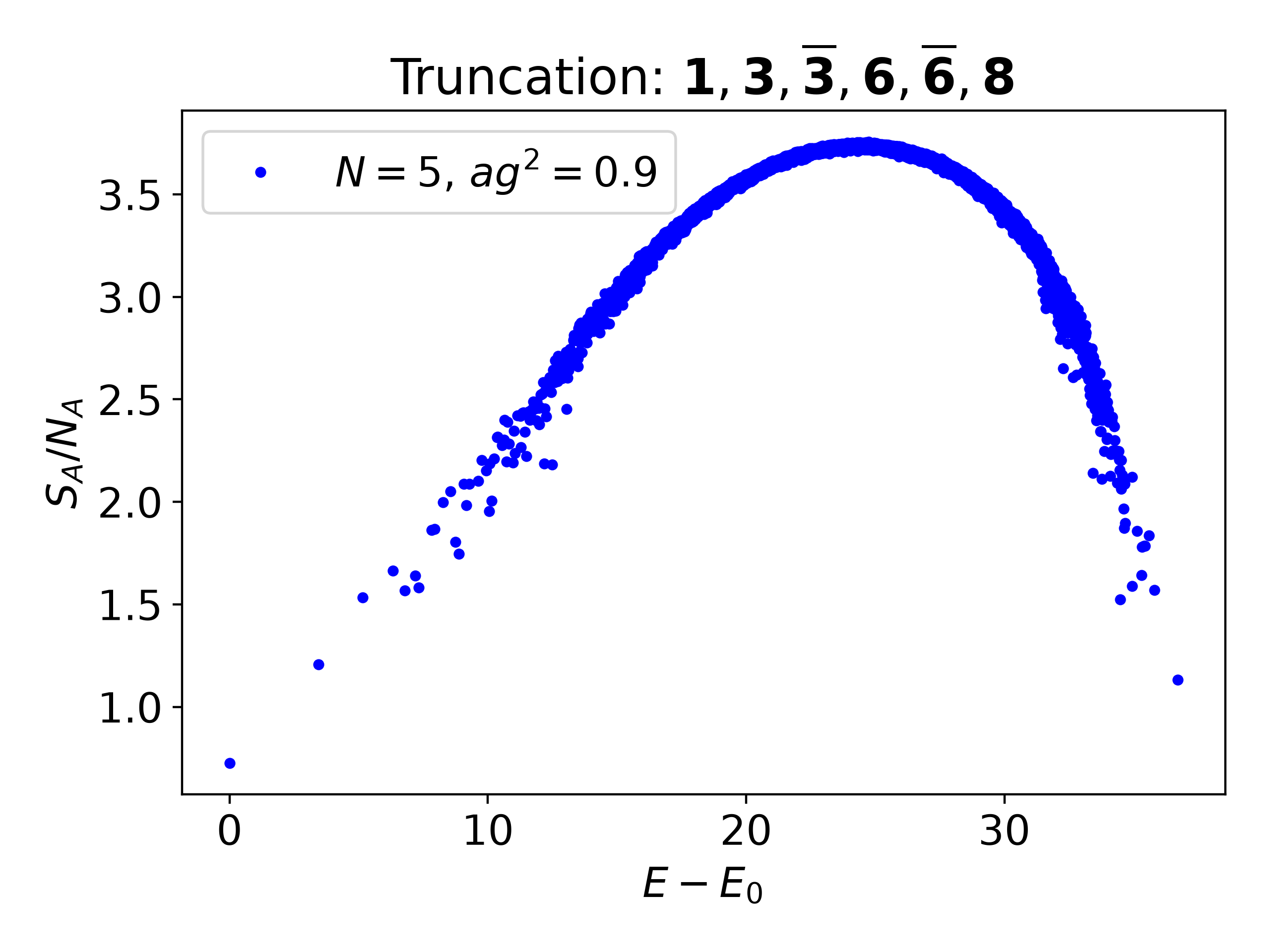}
    \caption{Half-chain entanglement entropy for a $N=5$ periodic chain at a coupling of $ag^2=0.9$ and the extended ($\irrep{1},\irrep{3},\airrep{3},\irrep{6},\airrep{6},\irrep{8}$) truncation.}
    \label{fig:SU3 high trunc scar test}
\end{figure}

In addition to analyzing statistical observables for the ETH we also consider the half-chain entanglement entropy for each energy eigenstate at a coupling that leads to equipartitioning between the electric and magnetic energy in order to search for the possible presence of scar states~\cite{ebner2024b,banerjee2021,budde2024,calajo2025,desaules2023,sau2024}, which would be visible as low-entanglement outliers in the middle of the spectrum, as was previously done in~\cite{ebner2024b} for SU(2). 
The chain is bipartitioned into two parts by cutting the chain such that the subsystems share four horizontal links.
The half chain entanglement entropy (scaled by the subsystem size) is shown in Fig.~\ref{fig:SU3 high trunc scar test}, demonstrating the same behavior as found for SU(2)~\cite{ebner2024b,li2026}\footnote{For an odd number of plaquettes we choose the smaller ``half'' of the chain as the subsystem.}.
For the extended ($\irrep{1},\irrep{3},\airrep{3},\irrep{6},\airrep{6},\irrep{8}$) truncation we do not find any scar state candidates in this entanglement plot\footnote{For the minimal truncation there are some states close to the center of this arc that deviate slightly from the other states, but as $N$ increases these states approach the arc more and more and should thus also not be interpreted as scar state candidates (see Appendix~\ref{app:minimal truncation}).}.
Although this does not by itself does rule out the existence of scar states in SU(3), our result constitutes circumstantial evidence against their existence.

\subsection{Subsystem ETH}
\label{sec:subETH results}
The following subsystem ETH analysis is restricted to plaquette chains of length $N\leq10$ and the minimal truncation due to computational limitations.
Following the analysis of Dymarsky, Lashkari and Liu~\cite{dymarsky2018a} we first demonstrate the exponential decay of the average variance
\begin{equation}
\label{eq:sigma}
    \sigma_{m,N}^2 = \frac{1}{d_{\Delta E}} \sum_a \Tr(\Delta \rho_a^2),
\end{equation}
with the system size $N$. 
Here 
\begin{equation}
\label{eq:rho diff}
    \Delta \rho_a = (\rho_{a+1}^A - \rho_a^A)/\sqrt{2}
\end{equation} 
is the difference of reduced density matrices of neighboring energy eigenstates and $d_{\Delta E}$ is the number of states within the energy band $|\Delta E| = 0.1(E_\mathrm{max}-\overline{E})$, where $E_\mathrm{max}$ denotes the largest energy eigenvalue in the spectrum and $\overline{E} \equiv E_\mathrm{mean}$ the spectral mean (we shift the spectrum such that $\overline{E}=0$ and center the band around the mean value).
The scaling of $\sigma_{m,N}$ with respect to the total system size gives a necessary condition for Eq.~\eqref{eq:subETH 1} due to the inequality
\begin{equation}
    \Tr{\Delta \rho^2} \leq 4 ||\Delta \rho ||^2 \leq d_A \Tr{\Delta \rho^2},
\end{equation}
where $d_A$ is the Hilbert space dimension of the subsystem $A$.
Thus exponential decrease of $\sigma_{m,N}^2$ implies the exponential decrease in Eq.~\eqref{eq:subETH 1}, since the spectral density $\rho(E)$ in a small energy window is approximately independent of the energy inside that window.
For the full minimally truncated SU(3) Hamiltonian we would expect the slope of this to be $-\ln(3)/2$ (since the slope is given by $-1/2 S(E)$, which for the qutrit chain gives $-\ln(3)/2$).

\begin{figure}
    \centering
    \includegraphics[width=\linewidth]{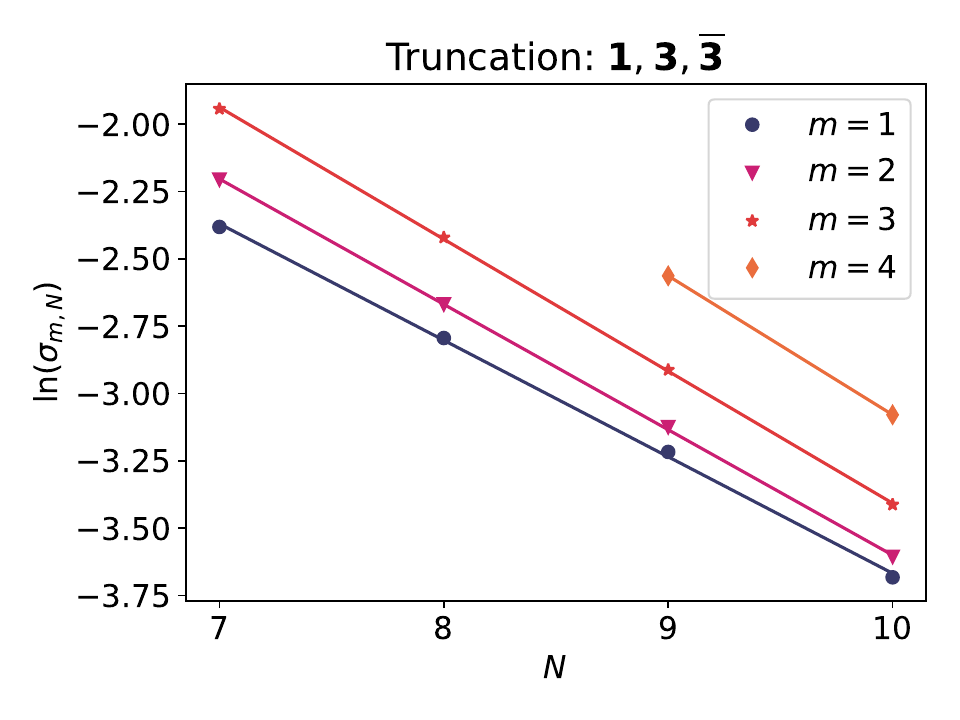}
    \caption{Logarithmic square root of the average variance $\sigma_{m,N}$ [see Eq.~\eqref{eq:sigma}]. The slope values are $\approx -0.4325\pm0.0008$, $-0.4656\pm0.0001$, $-0.4900\pm0.0001$ and $-0.5157$ for $m= 1$, 2, 3 and 4, respectively (no error for $m=4$, since there are only two data points).
    There are no $m = 4$ data points for $N < 9$, due to the subsystem ETH requirements $m < N/2$.}
    \label{fig:SU3 min trunc sigma}
\end{figure}

The numerical results are depicted in Fig.~\ref{fig:SU3 min trunc sigma} together with exponential fits showing that $\sigma_{m,N}$ decreases exponentially with the total system size and that the rate of decrease is roughly independent of subsystem size, i.e., that Eq.~\eqref{eq:subETH 1} hold for all subsystems with $m<N/2$.
The slope, however, is not in good agreement with the naively expected value of $\ln(3)/2$.
To obtain a better estimate for this slope we need to take into account that we block diagonalized the Hamiltonian, thus changing how the density of states scales with the system size.
For an $n$-site qutrit chain, a fixed momentum sector has dimension approximately $3^n/n$, while resolving charge-conjugation and reflection parities contributes additional constant factors at leading order. 
Assuming a Gaussian central spectrum with energy width proportional to $\sqrt n$, the sector density of states therefore scales as $\Omega_{\mathrm{sector}} \propto 3^n\,n^{-3/2}$. 
Applying the subsystem ETH scaling $\sigma_{m,N} \propto \Omega_{\mathrm{sector}}^{-1/2}$, assuming negligible additional size dependence in the prefactor, gives 
\begin{equation}
\ln\sigma_{m,N}\simeq b_m-\tfrac12N\ln3+\tfrac34\ln N,
\end{equation}
where $b_m$ is some constant subsystem size dependent shift.
For $7\leq n \leq 10$, this yields an effective slope of approximately -0.460, consistent with the numerical value $-0.462 \pm 0.024$, where the error denotes the standard deviation of the four fitted slopes.

Next we confirm that the reduced density matrix of each individual eigenstate is exponentially close to some universal density matrix $\rho^A(E)$, as required by Eq.~\eqref{eq:subETH 1}, by considering the quantity
\begin{equation}
\label{eq:max trace dist}
    \mathcal{M}_{m,N} \equiv \max_{a\in\Delta E}\Tr(\Delta\rho_a^2),
\end{equation}
where the maximum is taken over all eigenstates within the energy band $\Delta E$ and $\Delta \rho_a$ is defined as in Eq.~\eqref{eq:rho diff}.
This additional test is done to ensure that there are no individual eigenstates that break the exponential scaling, which could get suppressed by the averaging in Eq.~\eqref{eq:sigma}.
Again, $N$ denotes the total system size and $m$ the subsystem size. 
The numerical results are shown in Fig.~\ref{fig:SU3 min trunc M_m,n}, where we see the expected exponential fall-off of $\mathcal{M}_{m,N}$ with system size $N$.
In contrast to Fig.~\ref{fig:SU3 min trunc sigma}, where $\ln\sigma_{m,N} < \ln\sigma_{m+1,N}$, we do not get the same ordering here, presumably because finite size effects are larger for the maximal deviation between states as it can be affected more easily by single outliers.

\begin{figure}
    \centering
    \includegraphics[width=\linewidth]{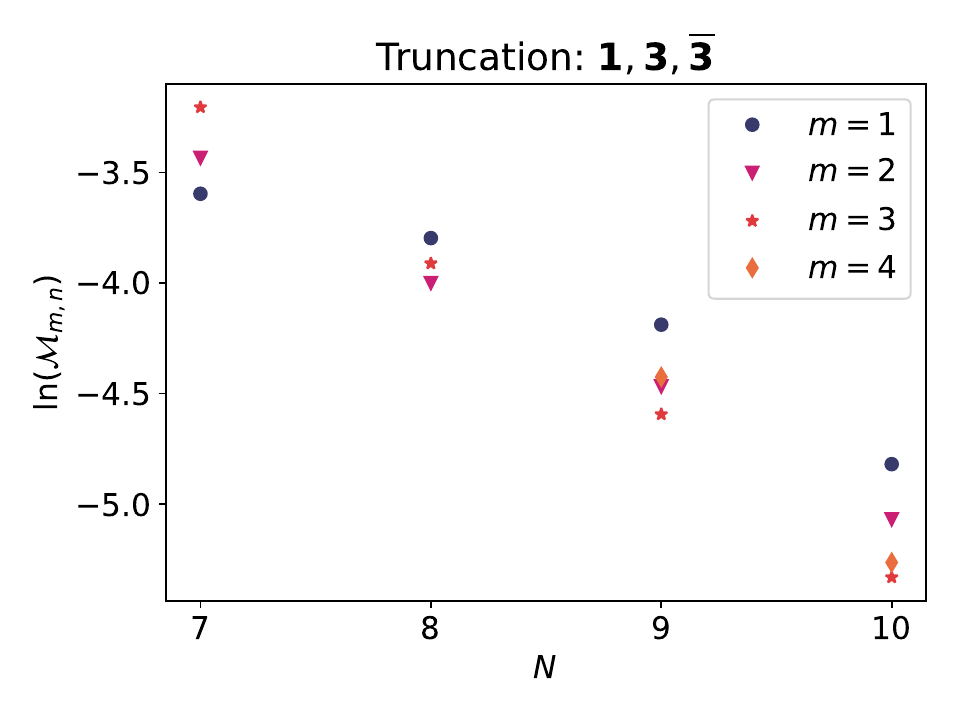}
    \caption{Logarithmic maximum trace distance $\mathcal{M}_{m,N}$ (as defined in Eq.~\eqref{eq:max trace dist}) in the energy band $|\Delta E| \leq 0.1(E_\mathrm{max}-E_{\rm mean}) = 0.1E_\mathrm{max}$ (since we shifted the spectrum to $\overline{E} = 0$) for the minimal truncation plaquette chain at $ag^2=0.9$.}
    \label{fig:SU3 min trunc M_m,n}
\end{figure}

\begin{figure}
    \centering
    \includegraphics[width=\linewidth]{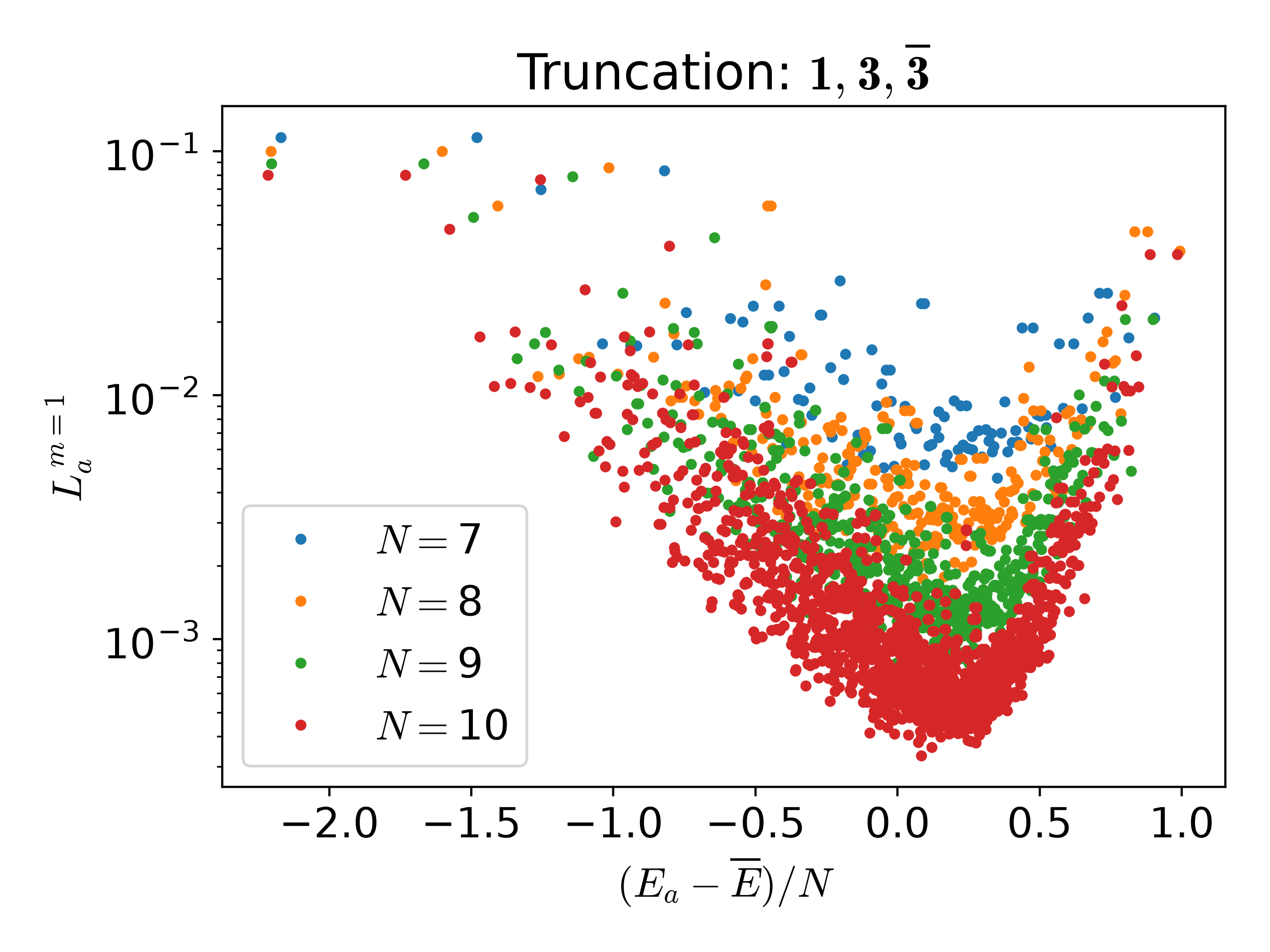}
    \caption{Maximum Hilbert-Schmidt norm $L_a^{m=1}$ [see Eq.~\eqref{eq:L_a}] of the off-diagonal matrices for a one plaquette subsystem for the minimal truncation at $ag^2=0.9$. States close to the spectral mean give lower values, the magnitude of $L_a$ decreases with increasing system size $N$.}
    \label{fig:SU3 min trunc L_0}
\end{figure}

\begin{figure}
    \centering
    \includegraphics[width=\linewidth]{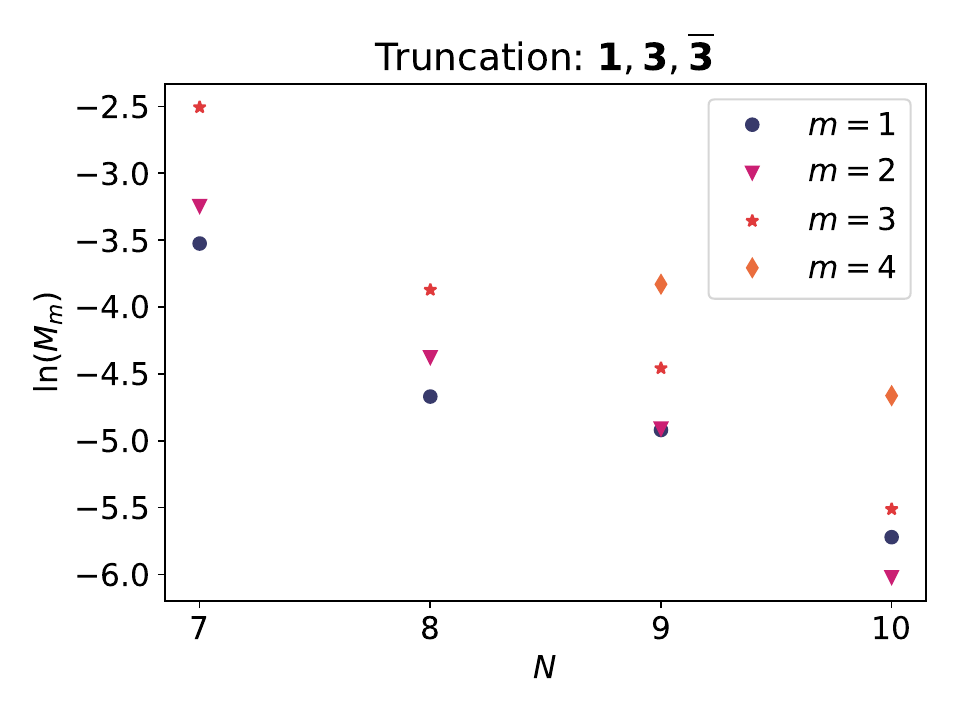}
    \caption{Maximum Hilbert-Schmidt norm $M_m$ [see Eq.~\eqref{eq:off-diagonal maxs}] of the off-diagonal matrices for all states within the band $|\Delta E| \leq 0.1E_\mathrm{max}$ (where again we shifted the spectrum to $\overline{E} = 0$) for various subsystem and total system sizes, respectively. Again we have $ag^2=0.9$.}
    \label{fig:SU3 min trunc M_m}
\end{figure}

Next we will consider the second condition for the subsystem ETH, given by Eq.~\eqref{eq:subETH 2} and show that it holds for all sufficiently excited $E_a \neq E_b$.
To this end for a subsystem of size $m$ we consider the quantity
\begin{equation}
\label{eq:off-diagonal maxs}
    M_m \equiv \max_{a\in \Delta E} \max_{b\neq a} \Tr [(\rho_{ab}^A)^\dagger \rho_{ab}^A]\, .
\end{equation}
To see why the outer maximum needs to only run over sufficiently excited states we first consider the quantity
\begin{equation}
\label{eq:L_a}
    L^A_a \equiv \max_{b\neq a} \Tr [(\rho_{ab}^A)^\dagger \rho_{ab}^A]\, .
\end{equation}
The subsystem ETH expectation is that this quantity should be suppressed exponentially [see Eg.~\ref{eq:subETH 2}], but as we can see from Fig.~\ref{fig:SU3 min trunc L_0} for $m=1$ this is only true for states that are close to the center of the spectrum. 
As the system size $N$ increases, the value of $L_a^{m=1}$ decreases exponentially for states that are close to the spectral mean $\overline{E}$.
For states that are further away from the spectral mean we see that for a fixed system size the magnitude of $L_a$ is larger than that close to the mean and we see that increasing $N$ does not significantly change the magnitude of $L_a$.
Therefore the subsystem ETH condition Eq.~\eqref{eq:subETH 2} only holds for states that are close to the spectral mean.

Thus for $M_m$ the second maximization only goes over states close to the center (here we take states from the energy band of width $\Delta E$ centered around the mean $\overline{E}$).
The results for $M_m$ shown in Fig.~\ref{fig:SU3 min trunc M_m} demonstrate the (approximately) exponential decrease of $M_m$ with total system size for states fulfilling $|\Delta E| \leq 0.1(E_\mathrm{max}-\overline{E})$.
The scaling with $N$ is again not perfectly smooth, presumably because we are considering rather small systems.

\begin{figure}
    \centering
    \includegraphics[width=\linewidth]{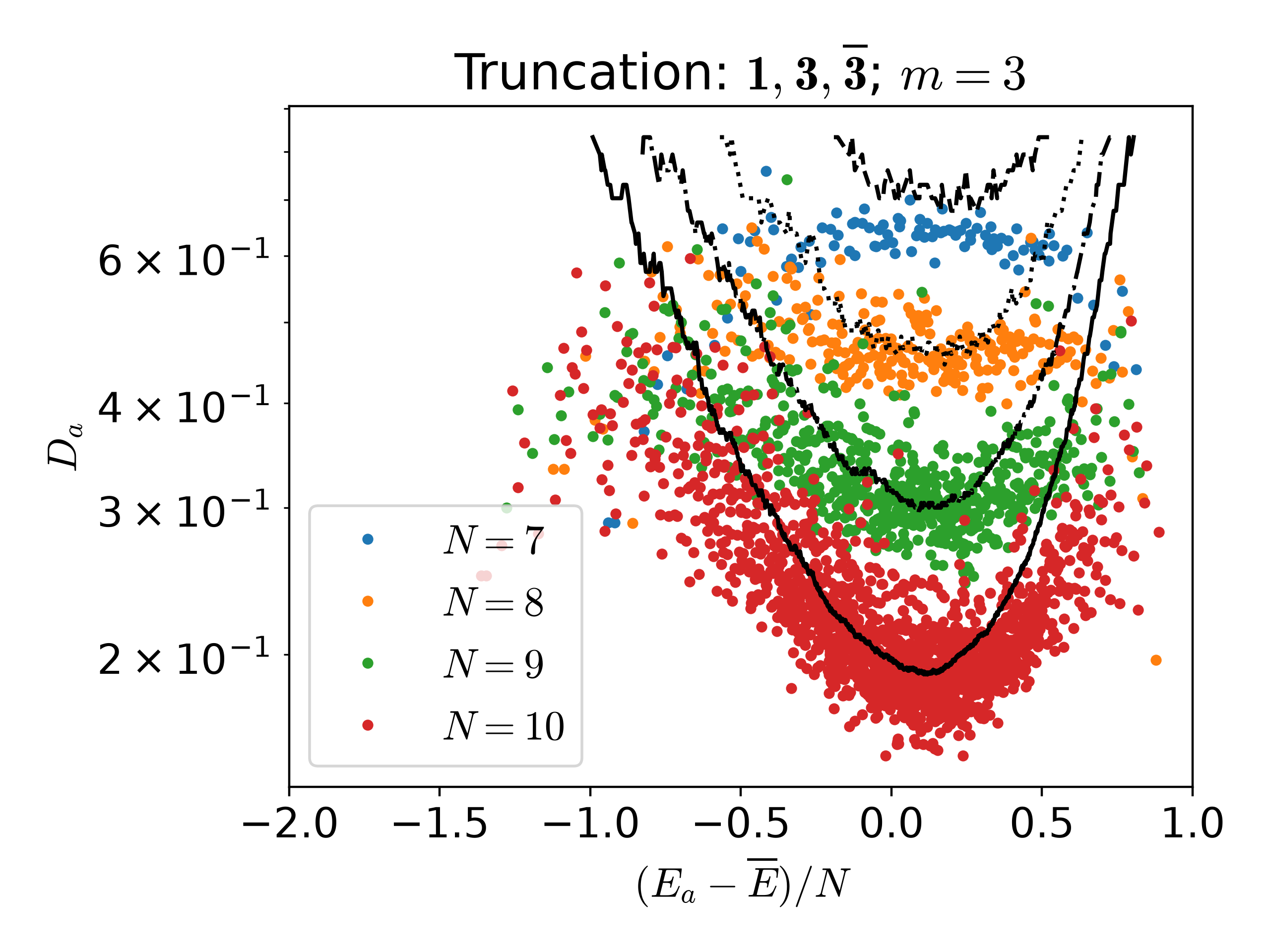}
    \caption{Trace norm distance $D_a^{m=3,N}$ [see Eq.~\eqref{eq:mc dist}] for a three plaquette subsystem and $\rho^A_\mathrm{mc}(E_a, \Delta E_\mathrm{mc}=1.0)$, where the states $|E_a\rangle$ for the microcanonical density matrix are chosen from the band $|\Delta E| \leq 0.1E_\mathrm{max}$ (where again we shifted the spectrum to $\overline{E} = 0$). Again we have $ag^2=0.9$. The reference estimate $C_m/\sqrt{\Omega(E_a)}$ shown as the black lines is normalized using the $N=10$ data.}
    \label{fig:mc dist}
\end{figure}

In their pioneering study of subsystem ETH, Dymarsky, Lashkari and Liu \cite{dymarsky2018a} showed that the universal subsystem density matrix $\rho^A(E)$ of Eq.~\eqref{eq:subETH 1} is well represented by the microcanonical density matrix (called $\rho_\mathrm{Q}(E)$ in ref.~\cite{dymarsky2018a}) but not by the canonical density matrix.
Following this lead and to more explicitly show that the subsystem ETH condition Eq.~\eqref{eq:subETH 1} is fulfilled, we consider the distance between the reduced density matrix $\rho_a^A$ and the microcanonical one 
\begin{equation}
    \rho^A_\mathrm{mc}(E_a, \Delta E_\mathrm{mc}) = \frac{1}{M_a(\Delta E_\mathrm{mc})} \sum_{|E_b\rangle \in \mathcal{W}_a(\Delta E_\mathrm{mc})} \rho^A_b,
\end{equation}
where we select states $|E_b\rangle$ from the set $\mathcal{W}_a(\Delta E_\mathrm{mc}) = \left\{|E_b\rangle: |E_b - E_a| \leq \frac{\Delta E_\mathrm{mc}}{2}\right\}$ and $M_a(\Delta E_\mathrm{mc})$ denotes the number of states in that set (the state $|E_a\rangle$ is included in $\mathcal{W}_a$.
Figure~\ref{fig:mc dist} shows our results for the trace norm 
\begin{equation}
\label{eq:mc dist}
    D_a^{m,N}(\Delta E_\mathrm{mc}) = ||\rho_a^A-\rho_\mathrm{mc}^A(E_a,\Delta E_\mathrm{mc})||,
\end{equation}
for $m=3$ and various total system sizes $N=7$ (blue), $8$ (orange), $9$ (green) and $10$ (red)\footnote{Unless stated otherwise we always use $\Delta E_\mathrm{mc} = 1.0$ here.}.
In addition to $D_a^{3,N}$ the figure also shows results for the averaged quantity
\begin{equation}
\overline{D}_a^{m,N} = C_m/\sqrt{\Omega_N(E_a)}
\end{equation}

as black lines. The normalization constant $C_m=\overline{D}_{m,N=10}\sqrt{\overline{\Omega}_{N=10}}$ is computed from the $N=10$ case 
The overline denotes a mean value and $\Omega_N(E_a)=M_a(\Delta E_\mathrm{mc})/\Delta E_\mathrm{mc}$ is the density of states per unit energy. For the density of states mean we take the average over an energy window $\Delta E \approx 1$ around $E_a$.
This reference measure provides an estimate for the ETH scaling, although for all $N$ the normalization is defined via the $N=10$ case.
Same as in Fig.~\ref{fig:SU3 min trunc L_0}, we see that the difference $D_a^{m,N}$ between the reduced density matrix and the microcanonical ensemble grows with distance from the spectral mean.
Furthermore, we see that $D_a^{m,N}$ decreases with increasing total system size $N$, with the $N=7$ case giving the highest $D_a$ values and also differing significantly from the estimate $\overline{D}_a^{m,N}$.
Therefore, we will exclude the $N=7$ case from the remaining plots.

\begin{figure}[h]
    \centering
    \includegraphics[width=\linewidth]{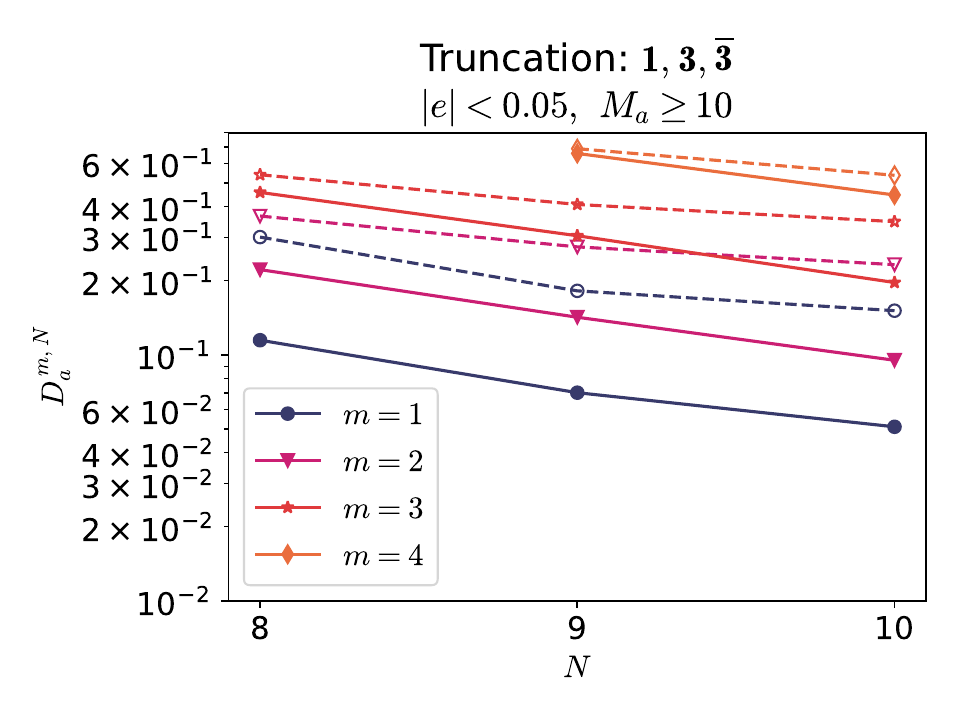}
    \caption{Scaling of the trace norm distance with total system size $N$ and subsystem size $m$. Here $e=(E-\overline{E})/N$ and again $ag^2=0.9$. The solid lines and symbols show the fit and data for the mean and the dashed lines and hollow symbols show the ones for the maximum of $D_a^{m,N}$.}
    \label{fig:mc mean/max}
\end{figure}

We next probe how typical and maximum deviations decrease with the total system size. Figure~\ref{fig:mc mean/max} shows the mean (solid) and maximum (dashed) of the distance $D_a^{m,N}$. 
We find that both distances decrease exponentially with $N$, showing that the subsystem ETH condition~\eqref{eq:subETH 1} is fulfilled using the mirocanonical subsystem density matrix $\rho_\mathrm{mc}^A(E_a)$ as the smooth reference matrix $\rho^A(E)$.
The small system sizes we were able to analyze make it difficult to judge wether the difference in slope between the mean and maxima is a finite size effect or not, but importantly both go down exponentially.

\begin{figure}
    \centering
    \includegraphics[width=\linewidth]{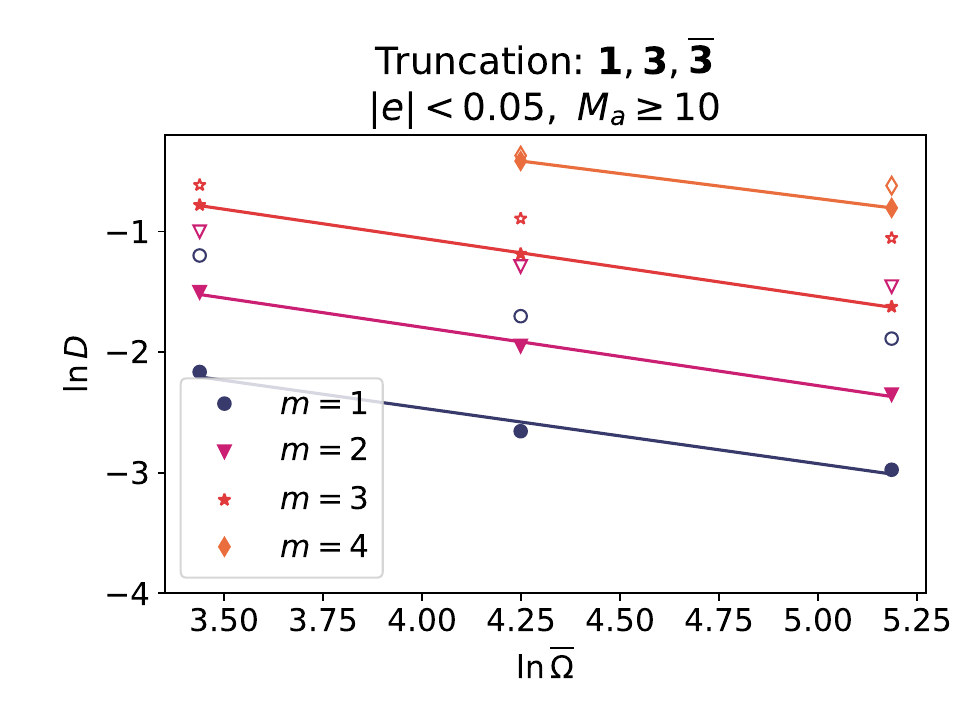}
    \caption{Scaling of the logarithmic trace norm with logarithmic density of states (average over an energy window of size one and centered around the spectral mean). The data points from left to right are for the different system sizes $N=8,9,10$, the coupling is fixed to $ag^2=0.9$. Here the solid lines and symbols again show the fit and data for the mean of $\ln D$, while the hollow data points show the maximum. The fitted slopes are $s_1=-0.462\pm0.009$, $s_2=-0.491\pm0.002$, $s_3=-0.460\pm0.001$ and $s_4=-415$ (no error for the $m=4$ slope, since there are only two data points).}
    \label{fig:mc dos mean/max}
\end{figure}

Finally, we checked whether these deviations actually scale with the expected exponent of the density of states, i.e., that $||\rho_a^A - \rho^A(E_a)||$ actually shows the correct exponential scaling with\footnote{The previously shown scaling with $N$ does not establish this by itself.} $\Omega$.
This is shown in Fig.~\ref{fig:mc dos mean/max}, where we find good agreement with the expected exponential slope $-1/2$, with the remaining deviations likely stemming from finite size effects (for numerical details see the figure caption).

\section{Conclusion}
\label{sec:conclusion}
In this work we investigated the validity of the eigenstate thermalization hypothesis (ETH) and its stronger operator-independent form, the subsystem ETH, for Hamiltonian $(2+1)$-dimensional pure SU(3) lattice gauge theory on plaquette chains. 

In order to establish the range of coupling constants in which the lattice gauge theory is chaotic, we first investigated the statistical properties of the spectrum for the minimal truncation ($\irrep{1}, \irrep{3}, \airrep{3}$) and the extended truncation ($\irrep{1}, \irrep{3}, \airrep{3}, \irrep{6}, \airrep{6}, \irrep{8}$) of the electric field representations. We found good agreement with GOE level statistics in the range $ag^2 \lesssim 1.5$.

We further found that the statistical properties of the off-diagonal matrix elements of the electric energy and single plaquette operators are consistent with the ETH and behave similarly as in the SU(2) gauge theory~\cite{ebner2024c}.
Furthermore, our analysis of the half-chain entanglement entropy for energy eigenstates reveals no clear evidence for quantum many-body scars near the center of the spectrum persisting with increasing system size or electric field truncation, indicating the absence of ergodicity breaking mechanisms.

We next investigated the validity of subsystem ETH by studying the fluctuations of the reduced density matrices of individual energy eigenstates. Computer resources only allowed us to study this property for the minimal electric field truncation $\irrep{1}, \irrep{3}, \airrep{3}$.
We found that both the average and the maximal differences between reduced density matrices of neighboring energy eigenstates in the middle of the spectrum decrease exponentially with the system size.
Taking into account the finite-size corrections to the density of states arising from the symmetry sector decomposition and the spectral width, we found good agreement with the scaling property predicted by the subsystem ETH. 
In addition, we observe exponential suppression of the off-diagonal reduced density matrices with increasing system size.
Our results thus provide numerical evidence for both signatures of subsystem ETH in the minimally truncated SU(3) gauge theory.
Furthermore, we showed that the reduced density matrix of our system is exponentially close to the microcanonical one, giving a concrete example for the first subsystem ETH condition.

These findings indicate that thermalization in non-Abelian gauge theories is not restricted to expectation values of specific local observables but extends to the entire reduced density matrices of  spatial subsystems.
This provides a microscopic basis for the emergence of local thermal equilibrium in non-Abelian gauge theories and further motivates the assumption of local equilibration underlying the hydrodynamic description of the quark-gluon plasma.
It will be particularly interesting to investigate the validity of the subsystem ETH for higher electric field truncations, three-dimensional lattice geometries such as triamond~\cite{kavaki2024,kavaki2025} or hyper-honeycomb~\cite{li2026} lattices, and in the presence of dynamical fermions. This would bring us closer to a microscopic understanding of the thermalization of QCD matter in relativistic heavy-ion collisions.

\section{Acknowledgments}
We thank Lukas Ebner, Jad Halimeh, Joseph Lap, Jakob Minar, and Leonhard Schmotzer for stimulating discussions.
The authors gratefully acknowledge the scientific support and HPC resources provided by the Erlangen National High Performance Computing Center (NHR@FAU) of the Friedrich-Alexander-Universität Erlangen-Nürnberg (FAU).
D.H. and B.M. acknowledge support by the National Science Foundation (Project PHY-2434506).
B.M. also acknowledges support by the U.S. Department of Energy, Office of Science (Grant DE-FG02-05ER41367).
X.Y. is supported by the U.S. Department of Energy, Office of Science, Office of Nuclear Physics, InQubator for Quantum Simulation (IQuS) (https://iqus.uw.edu) under Award Number DOE (NP) Award DE-SC0020970 via the program on Quantum Horizons: QIS Research and Innovation for Nuclear Science.
D.H., A.S., and C.S. are supported by the DFG (German Research Foundation, grant 553079183).
C.S. acknowledges financial support from the German Academic Scholarship Foundation (Studienstiftung des deutschen Volkes) and the Elite Network of Bavaria through the Marianne-Plehn-Program.

\bibliographystyle{apsrev4-1}
\bibliography{refs.bib}

\FloatBarrier
\appendix
\section{Results for the Extended Truncation}
\label{app:Further Results}
\begin{figure}
    \centering
    \includegraphics[width=\linewidth]{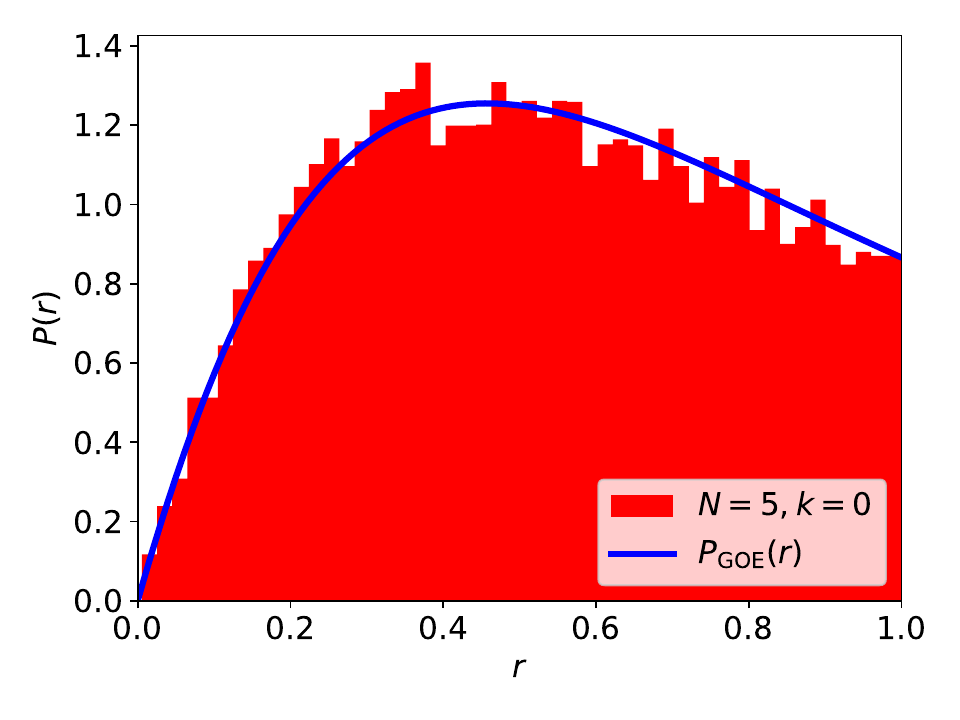}
    \caption{Restricted gap ratio distribution for the extended ($\irrep{1},\irrep{3},\airrep{3},\irrep{6},\airrep{6},\irrep{8}$) truncation and $N=5$ at a coupling of $ag^2=0.9$, overlayed with the GOE prediction Eq.~\eqref{eq:GOE gap ratio}.}
    \label{fig:SU3 high trunc gap ratio}
\end{figure}

\begin{figure}
    \centering
    \includegraphics[width=\linewidth]{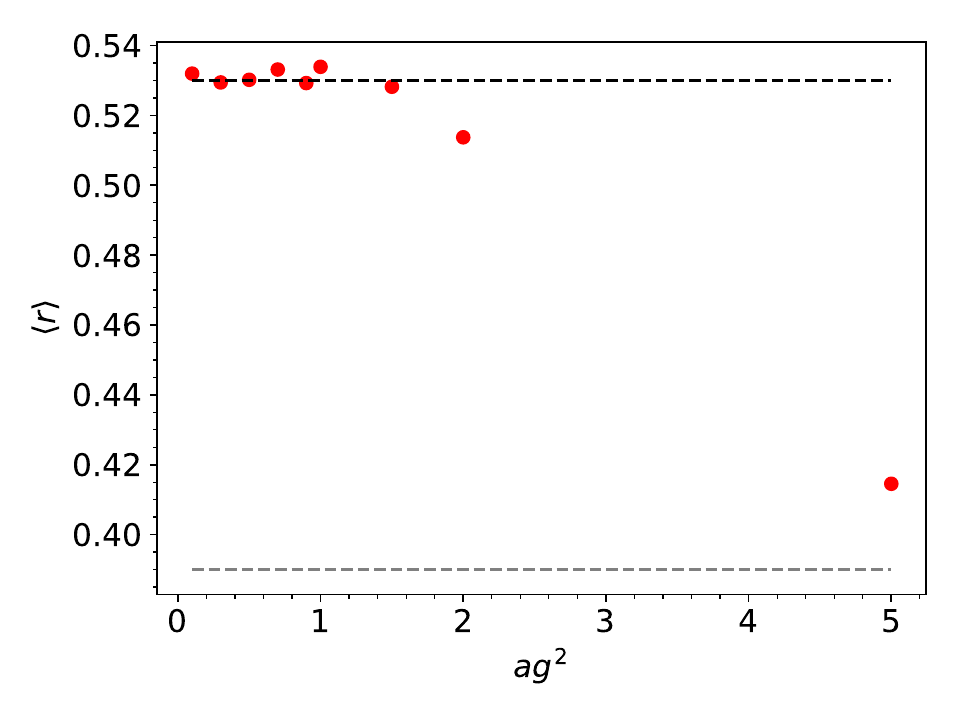}
    \caption{Mean restricted gap ratio for the extended ($\irrep{1},\irrep{3},\airrep{3},\irrep{6},\airrep{6},\irrep{8}$) truncation at various couplings and $N=5$. The top dashed line shows the corresponding GOE value $\langle r \rangle_\mathrm{GOE} \approx 0.53$, while the bottom one shows the Poisson value $\langle r \rangle_\mathrm{Poisson} \approx 0.39$.}
    \label{fig:SU3 high trunc mean restricted gap ratio}
\end{figure}

The figures in this appendix are analogous to what is shown in~\cite{ebner2024c}.
Figure~\ref{fig:SU3 high trunc gap ratio} shows the gap ratio for the extended ($\irrep{1},\irrep{3},\airrep{3},\irrep{6},\airrep{6},\irrep{8}$) truncation on a $N=5$ chain.
As expected, we see good agreement between the numerical data and the ideal GOE gap ratio $P_\mathrm{GOE}(r)$ as defined in Eq.~\eqref{eq:GOE gap ratio}.
Taking the mean of this restricted gap ratio and varying the coupling constant $ag^2$, we can determine in which coupling regime the system is ergodic, i.e., has the same mean restricted gap ratio as a pure GOE system.
This is shown in Fig.~\ref{fig:SU3 high trunc mean restricted gap ratio}, where we see that the system is close to the GOE value for $ag^2\lesssim1.5$.

\begin{figure}
    \centering
    \includegraphics[width=\linewidth]{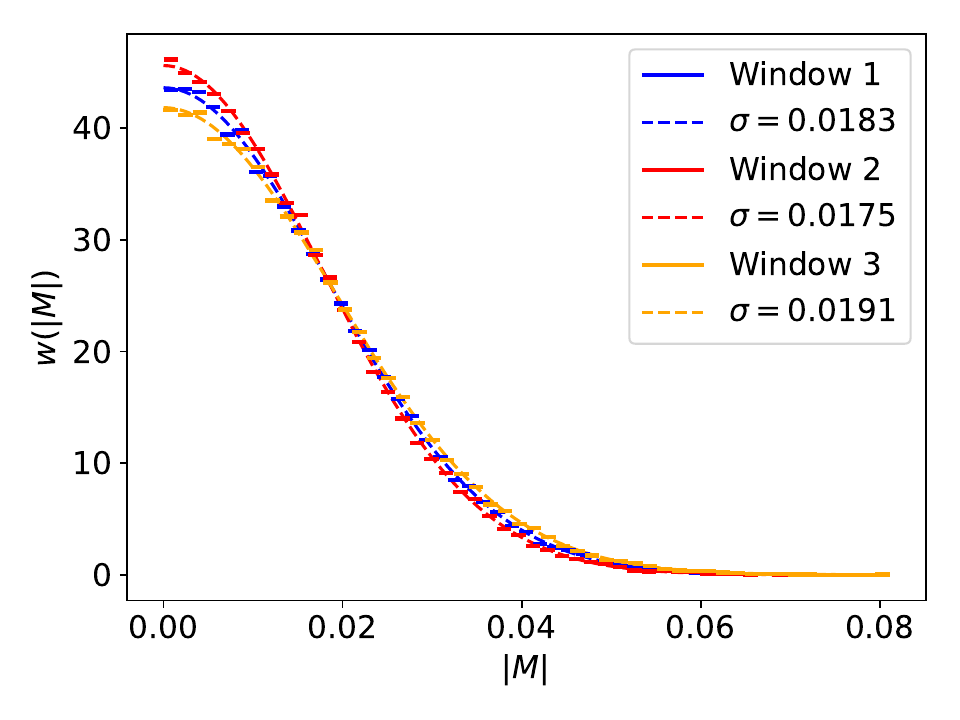}
    \caption{$N=5$ extended ($\irrep{1},\irrep{3},\airrep{3},\irrep{6},\airrep{6},\irrep{8}$) truncation distribution for $|M_{\alpha\beta}|$ as defined in the text for the energy windows shown in Fig.~\ref{fig:SU3 high trunc level density} and an energy difference range of $0.02 < |\omega| < 0.04$ together with a Gaussian fit at $ag^2=0.9$.}
    \label{fig:SU3 high trunc E matrix elements}
\end{figure}

As noted in the main text, the SU(3) Hamiltonian can be made real by a suitable change of basis, which means that the operator elements should follow a Gaussian distribution.
This is shown for $|M_{\alpha\beta}|=|\langle\alpha|H_\mathrm{el}|\beta\rangle$ in Fig.~\ref{fig:SU3 high trunc E matrix elements} for an energy difference range $0.02 \leq |\omega| \equiv |E_a-E_b| \leq 0.04$ in the three energy windows shown in Fig.~\ref{fig:SU3 high trunc level density}.
We see that for all three windows the data nicely follows the Gaussian fit and gives similar fit values for $\sigma$ for all windows.

\begin{figure}
    \centering
    \includegraphics[width=\linewidth]{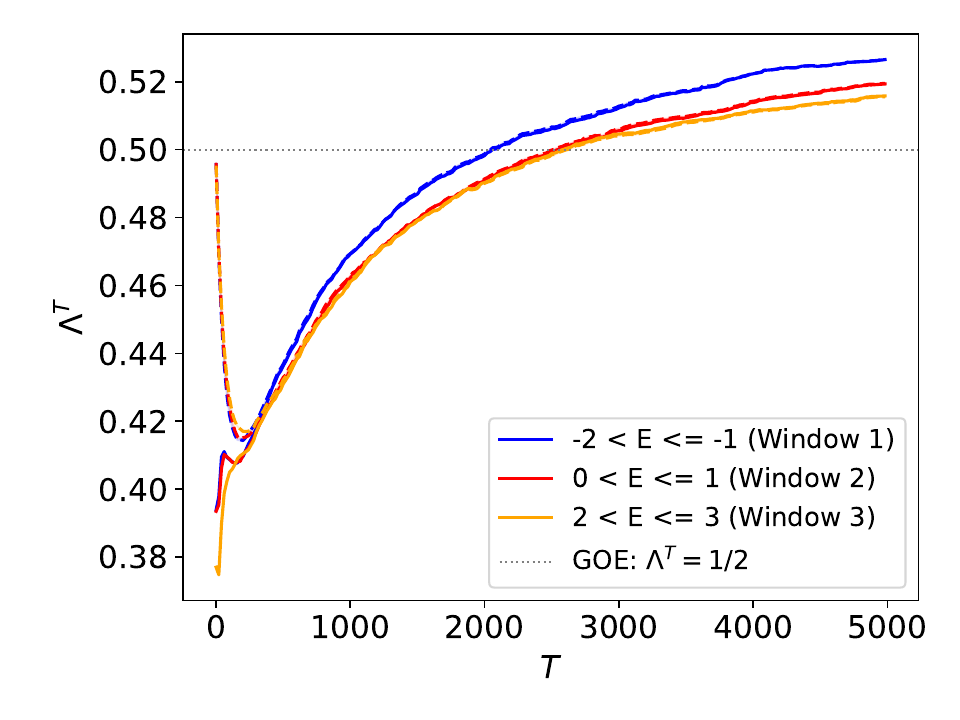}
    \caption{$N=5$ extended ($\irrep{1},\irrep{3},\airrep{3},\irrep{6},\airrep{6},\irrep{8}$) truncation. GOE measure $\Lambda^T$ for $\mathcal{O} \equiv H_\mathrm{el}$ and the sign randomized $\Lambda^T$ for the energy bands shown in Fig.~\ref{fig:SU3 high trunc level density} at $ag^2=0.9$ (averaged over 500 sign randomized matrices). Initially, there are $\approx 3.2\,$M non-zero matrix elements, at $T=100$ there are $\approx 380\,$k and at $T=5000$ there are $\approx 8\,$k elements. The sign randomized values are initially larger than the non-randomized ones and are strongly overlapping between the different energy windows for small $T$ values.}
    \label{fig:SU3 high trunc Lambda_T}
\end{figure}

Lastly, we want to analyze the GOE measure $\Lambda^T$, as defined in Eq.~\eqref{eq:lambdaT}.
For perfect GOE matrices one would expect $\Lambda^T \to 1/2$ for large $T$, which is not always the case for finite sized plaquette chain systems~\cite{ebner2024c}.
Figure~\ref{fig:SU3 high trunc Lambda_T} shows $\Lambda^T$ for $T \leq 5000$.
Also shown in this plot are results for a sign-randomized version of $\Lambda^T$, where the signs of the matrix elements are randomly chosen and then averaged over 500 of these randomized matrices.
This additional measure is plotted to test for dominant correlations between individual matrix elements.
We see that initially $\Lambda^T$ and its sign randomized version deviate strongly, but quickly approach each other and are indistinguishable for $T\gtrsim300$ for all energy windows considered here.
We note that the measure does not settle around the ideal GOE value $1/2$ but grows beyond it, similar to what was found in~\cite{ebner2024c} for the hexagonal lattice.
We could not extend the plot to even higher values of $T$, because fewer and fewer off-diagonal matrix elements contribute for increasing $T$ until only the diagonal entries remain making it impossible to determine a meaningful $\Lambda^T$ measure.

\FloatBarrier
\section{Results for the Minimal Truncation}
\label{app:minimal truncation}
\begin{figure}[!htbp]
    \centering
    \includegraphics[width=\linewidth]{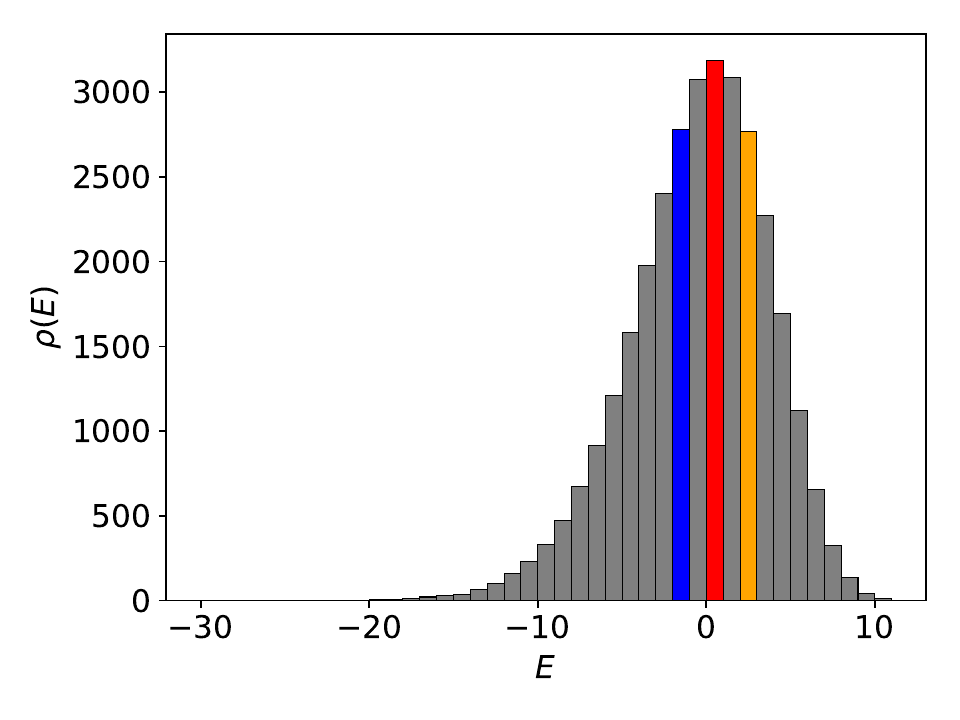}
    \caption{$N=13$ minimal truncation level density at $ag^2=0.9$. The energy windows are $-2 < E < -1$ (blue), $0 < E < 1$ (red) and $2 < E < 3$ (orange), where $E$ denotes the mean subtracted eigenenergy $E_a - \overline{E}$.}
    \label{fig:low level density}
\end{figure}

\begin{figure}[!htbp]
    \centering
    \includegraphics[width=\linewidth]{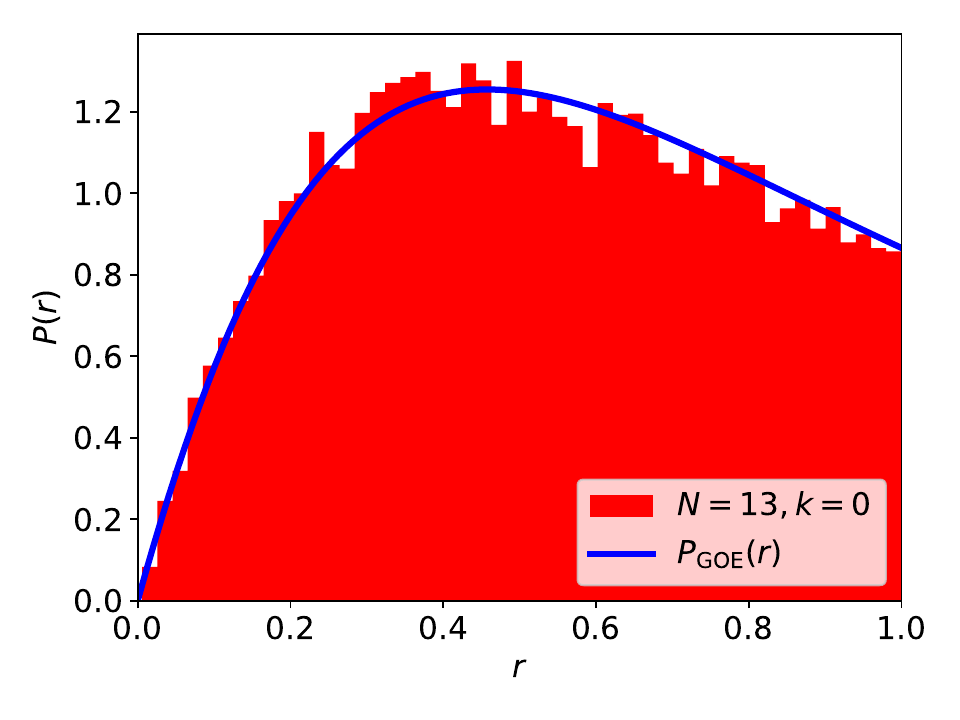}
    \caption{$N=13$ minimal truncation gap ratio at $ag^2=0.9$.}
    \label{fig:low gap ratio}
\end{figure}

In addition to the extended truncation used in the operator ETH part of the main body of this paper we also analyzed the minimal truncation used in~\cite{chen2026b}.
The analysis is analogous to the higher truncation analysis and is performed for a $N=13$ periodic chain.
First, we consider some statistical aspects of the system, namely the level density (see Fig.~\ref{fig:low level density}), where again we find a similar distribution as for the extended truncation.
Furthermore, figures~\ref{fig:low gap ratio} and~\ref{fig:low mean gap ratio}) show the restricted gap ratio $P(r)$ at a coupling of $ag^2=0.9$ and how it changes with varying coupling $ag^2$.
Similar as in the extended truncation case, we find that the system is close to the ideal GOE restricted gap ratio for $ag^2 \lesssim 1.0$.

\clearpage
\onecolumngrid

\makeatletter
\newenvironment{appendixplot}[1]{%
  \begin{minipage}[c]{#1}%
  \def\@captype{figure}%
  \centering
}{%
  \end{minipage}%
}
\makeatother

\noindent
\begin{appendixplot}{.485\linewidth}
    \includegraphics[width=.82\linewidth]{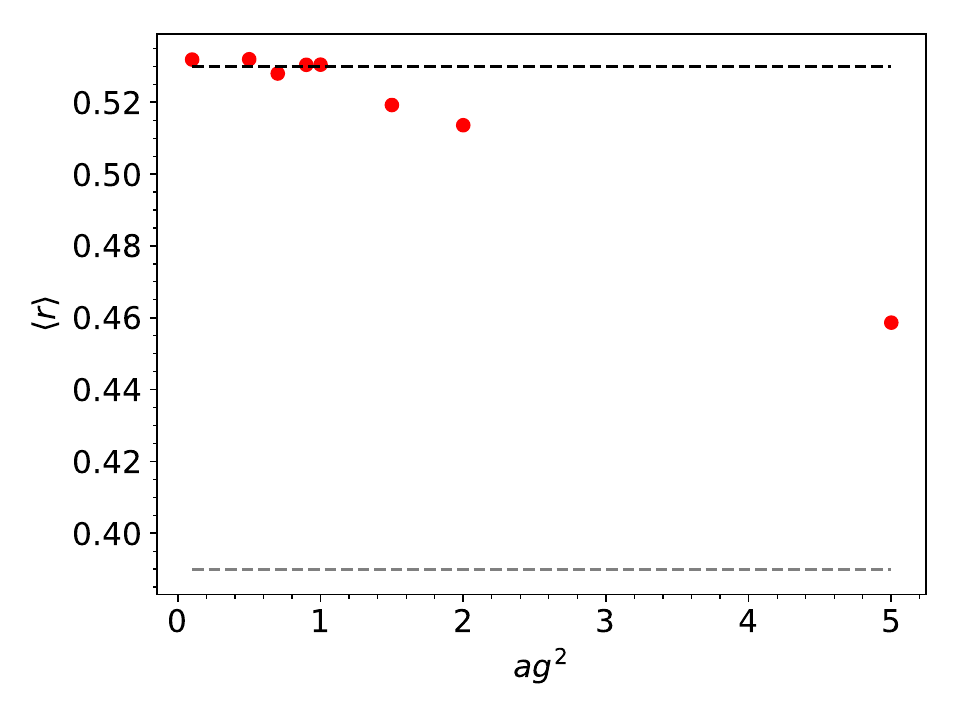}
    \caption{$N=13$ minimal truncation mean restricted gap ratio. The dashed lines show the GOE and Poisson results (black and gray, respectively)}
    \label{fig:low mean gap ratio}
\end{appendixplot}\hfill
\begin{minipage}[c]{.485\linewidth}
For the GOE measure $\Lambda^T$, we find the same behavior as for the extended truncation (see Fig.~\ref{fig:low Lambda^T}; $N=12$ left, $N=13$ right), where for all energy windows the data exceeds the ideal GOE value of $1/2$.
This seems to not be a finite size effect, since it persists at increased system size.

The spectral function in the foundational ETH relation (Eq.~\eqref{eq:ETHintro}) describes thermal properties of the dynamical system beyond standard random matrix theory.  
Figures~\ref{fig:low spec func hist} and~\ref{fig:low spec func} show the distribution of the off-diagonal matrix elements for the three different energy windows shown in Fig.~\ref{fig:low level density} and the spectral function $f_\mathrm{el}(\omega,E)$ for an energy difference range of $0.02 \leq \omega \leq 1$.
We see that the matrix-element distribution nicely follows a Gaussian and that the spectral function behave similar as in the extended truncation case, but with a less steep exponential drop off for larger $|\omega|$.
\end{minipage}\par
\vfill

\noindent
\begin{appendixplot}{1\linewidth}
    \subfloat[]{\includegraphics[width=.40\linewidth]{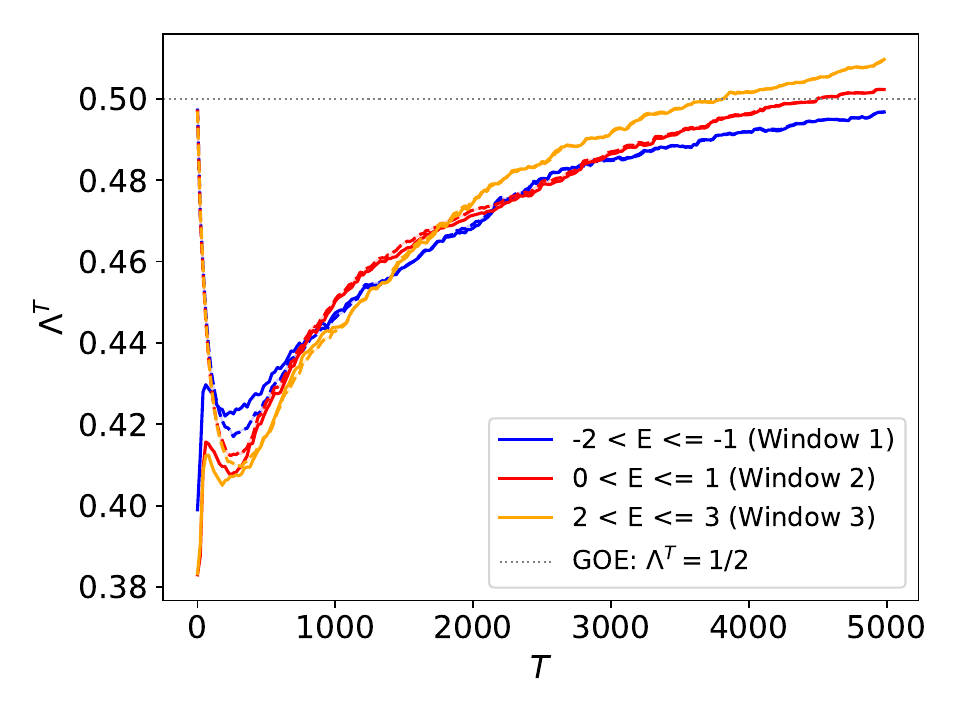}}
    \hspace{.10\linewidth}
    \subfloat[]{\includegraphics[width=.40\linewidth]{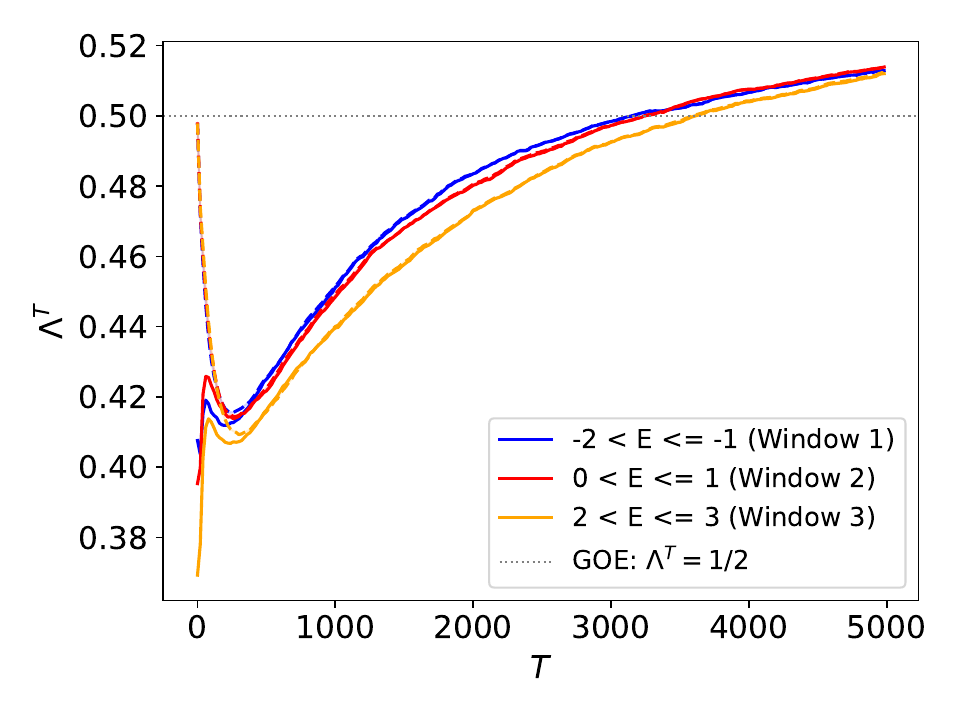}}
    \caption{Left: $N=12$; Right: $N=13$ minimal truncation $\Lambda^T$ GOE measure (with sign randomized measure as dashed lines; averaged over 500 sign randomized matrices) for the total electric energy operator. The energy windows correspond to the ones shown in Fig.~\ref{fig:low level density}. For the $N=13$ system initially, there are $\approx 6.8\,$M non-zero matrix elements, at $T=100$ there are $\approx 820\,$k and at $T=5000$ there are $\approx 17\,$k elements.}
    \label{fig:low Lambda^T}
\end{appendixplot}\par
\vfill

\noindent
\begin{appendixplot}{.485\linewidth}
    \includegraphics[width=.82\linewidth]{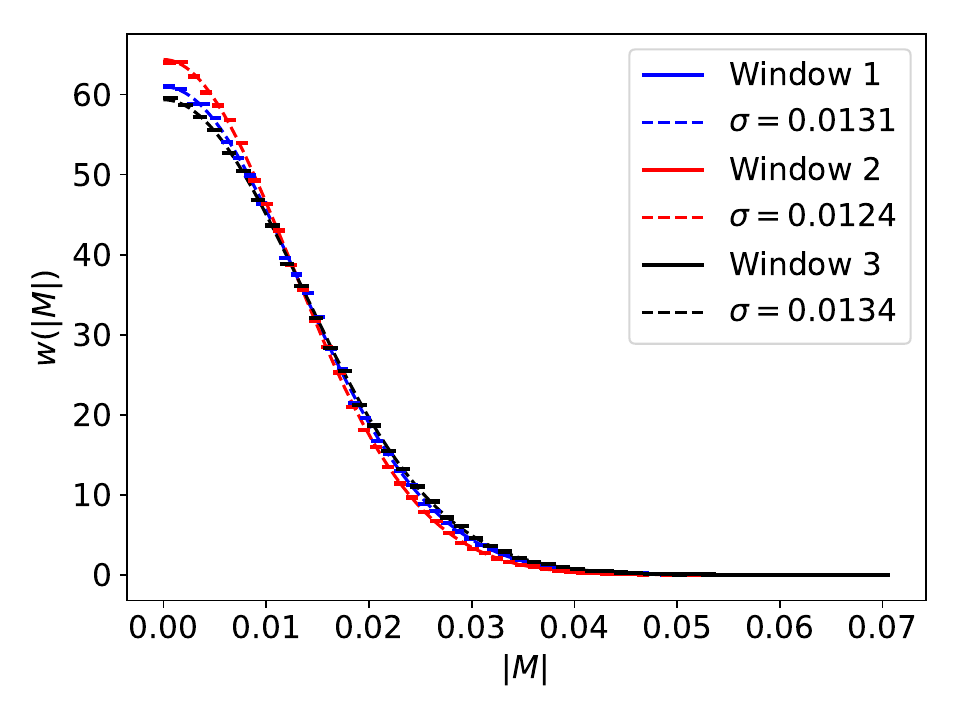}
    \caption{$N=13$ minimal truncation $|M_{\alpha\beta}|$ distribution for states from the energy windows shown in Fig.~\ref{fig:low level density} that are in the energy difference range $0.02 < |\omega| = |E_a-E_b| < 0.04$.}
    \label{fig:low spec func hist}
\end{appendixplot}\hfill
\begin{appendixplot}{.485\linewidth}
    \includegraphics[width=.82\linewidth]{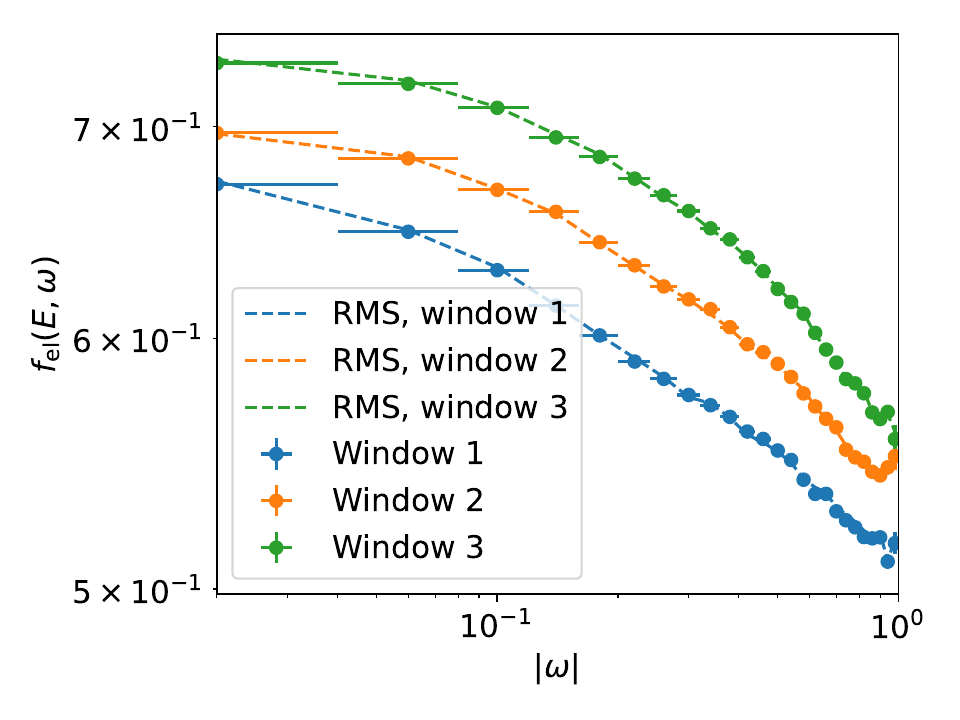}
    \caption{$N=13$ minimal truncation spectral function $f_\mathrm{el}(E,\omega)$ for the energy windows shown in Fig.~\ref{fig:low level density} and a coupling of $ag^2=0.9$.}
    \label{fig:low spec func}
\end{appendixplot}\par

\clearpage
\noindent
\begin{appendixplot}{.485\linewidth}
    \includegraphics[width=.89\linewidth]{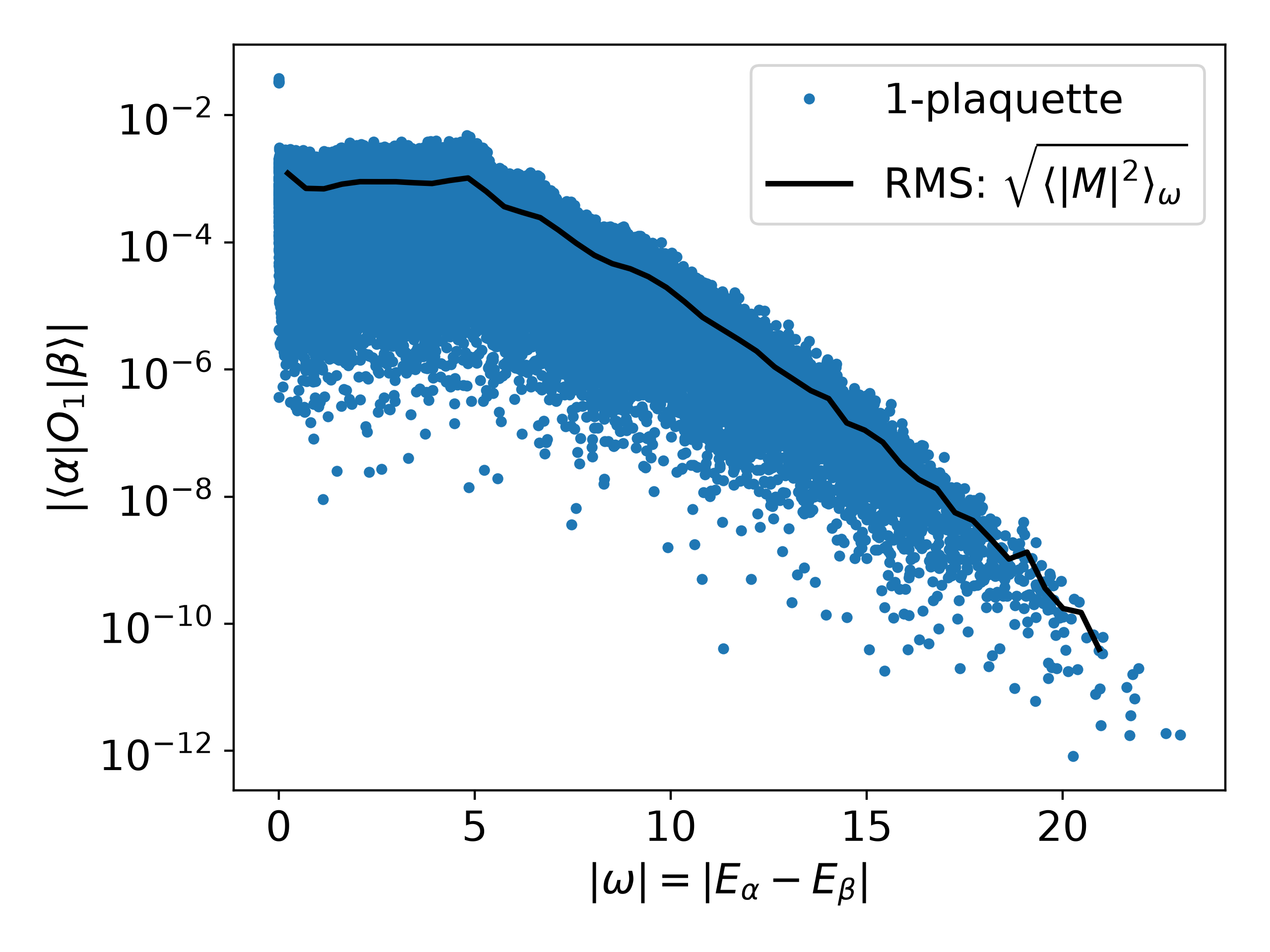}
    \caption{$N=13$ minimal truncation single plaquette operator off-diagonal matrix elements for states with $0 < |\omega| = |E_a - E_b|$, with the square root of the second moment as a solid black line.}
    \label{fig:low plaq op}
\end{appendixplot}\hfill
\begin{minipage}[c]{.485\linewidth}
Additionally, Fig.~\ref{fig:low plaq op} shows the off-diagonal matrix elements of the single plaquette operator, where we see the same plateau and fall-off behavior as in the extended truncation case and as was already found for SU(2)~\cite{ebner2024c}.

Finally, we analyze the entanglement entropy of the system, again at a coupling of $ag^2=0.9$, where the electric and magnetic energy are roughly equipartitioned.
We see that the entanglement entropy is compatible with the ETH (see Fig.~\ref{fig:low EE}) and find no clear candidates for scar states\footnotemark.
Furthermore, we see that the arcs smooth out with increasing system size.
This does not conclusively rule out the existence of scar states in SU(3), but only hints at the absence of scar states like the ones found for minimally truncated SU(2) in~\cite{ebner2024b}.
\end{minipage}\par
\footnotetext{The few states that are close to the middle of the arc and not in line with the other data points move closer and closer towards the arc with increasing system size, indicating that in the $N \rightarrow \infty$ limit they would no longer appear as separate from the arc.}
\medskip

\noindent
\begin{appendixplot}{1\linewidth}
    \subfloat[]{\includegraphics[width=.395\linewidth]{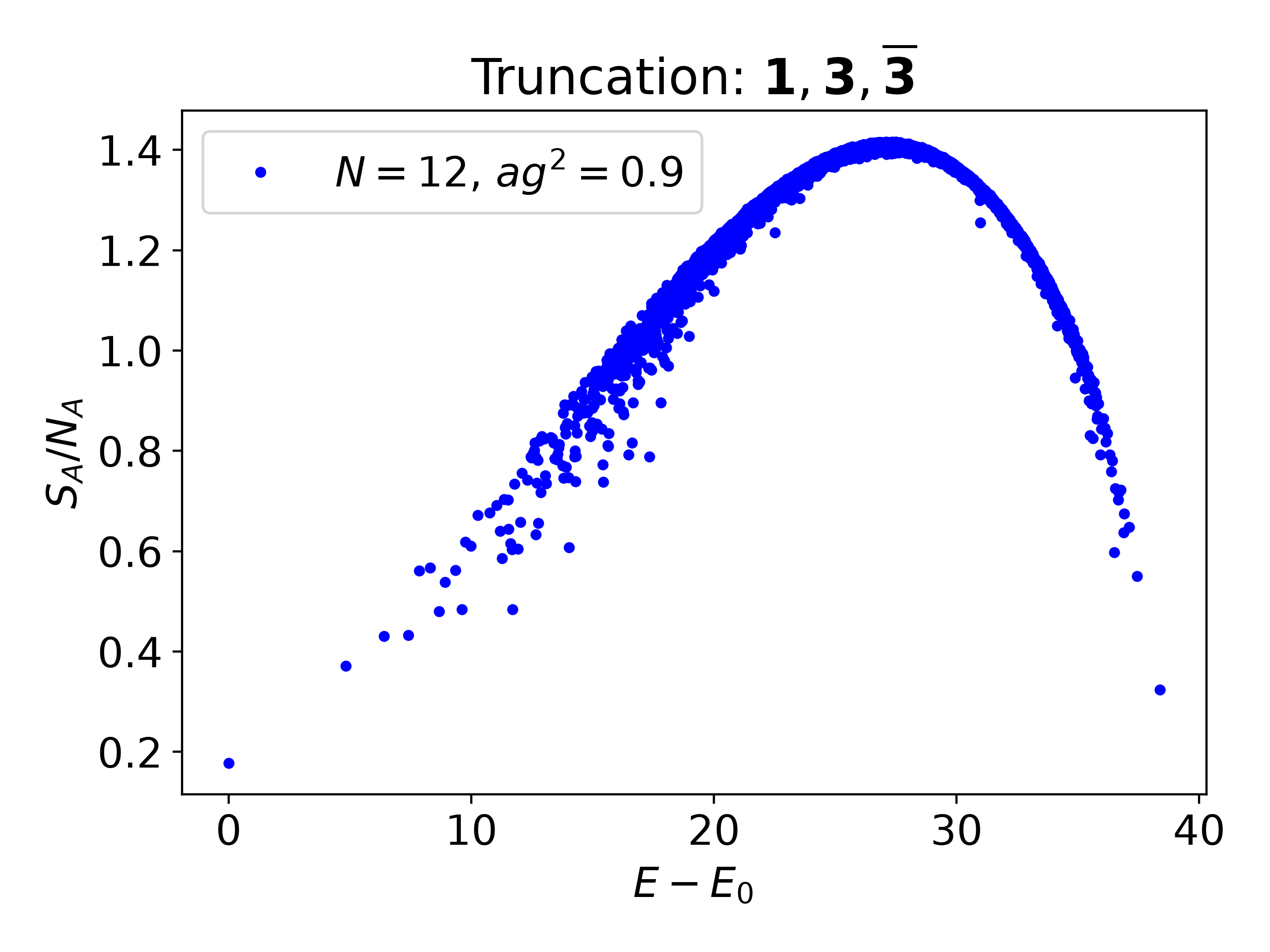}}
    \hspace{.065\linewidth}
    \subfloat[]{\includegraphics[width=.395\linewidth]{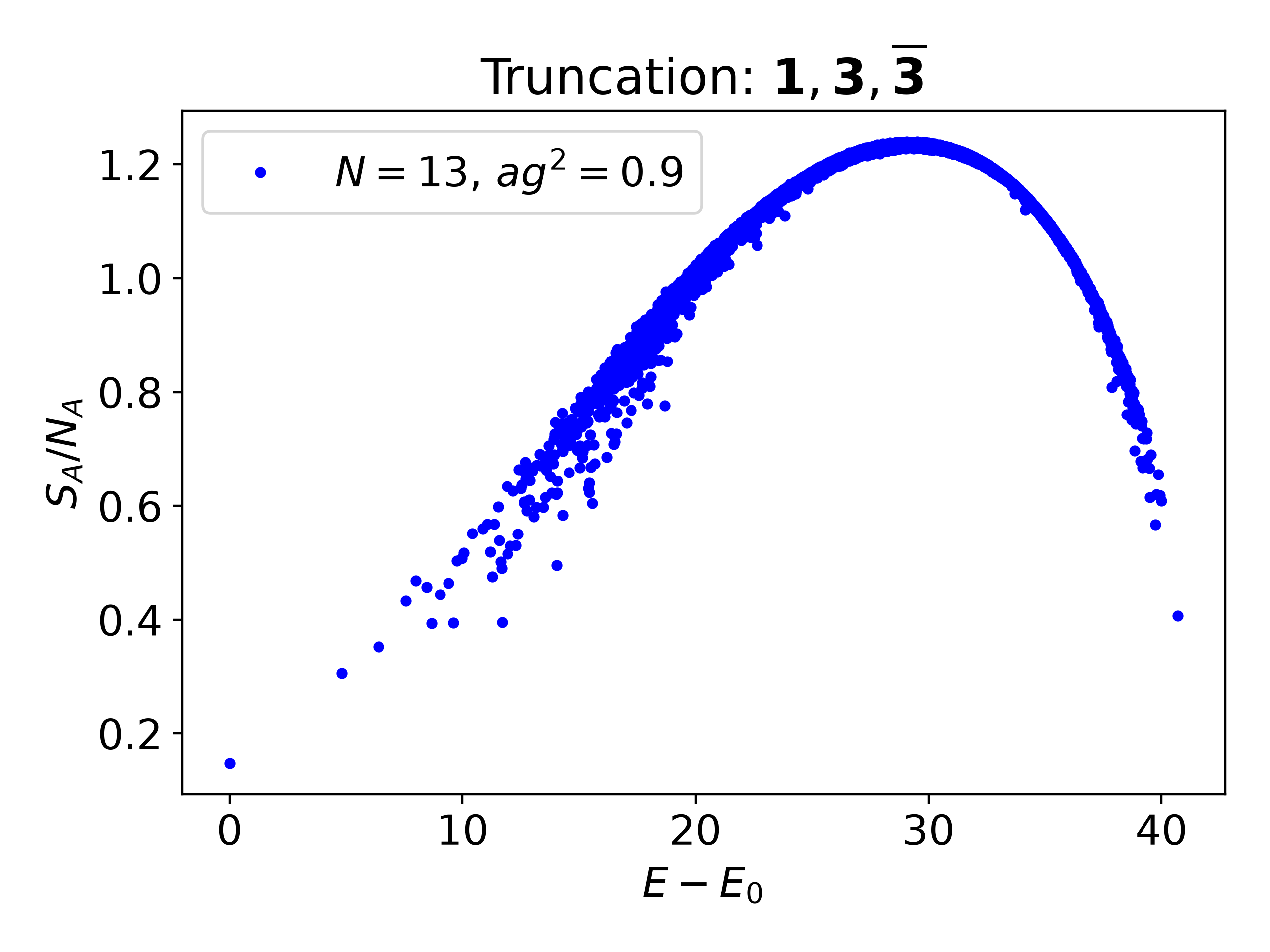}}
    \par
    \subfloat[]{\includegraphics[width=.395\linewidth]{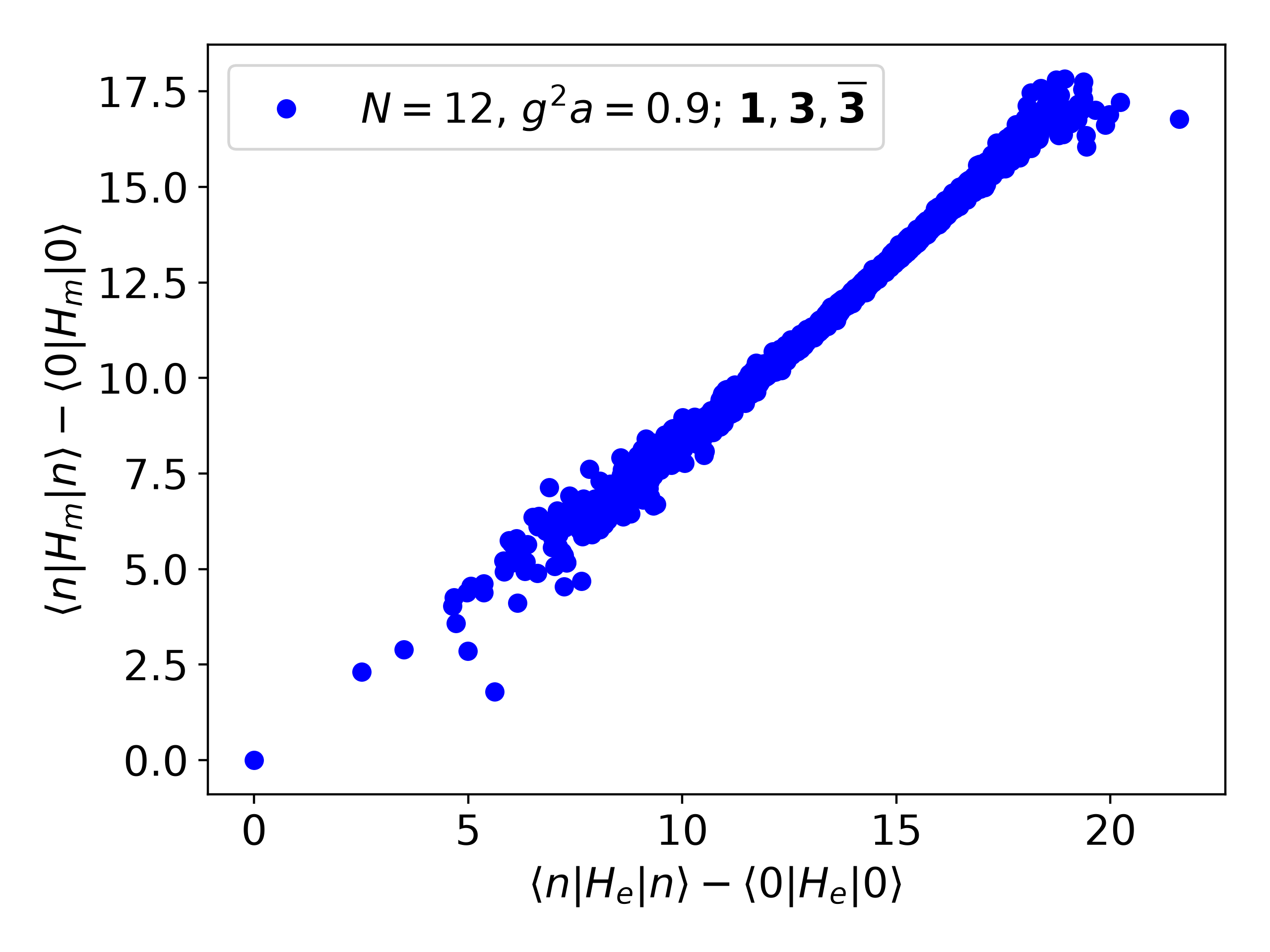}}
    \hspace{.065\linewidth}
    \subfloat[]{\includegraphics[width=.395\linewidth]{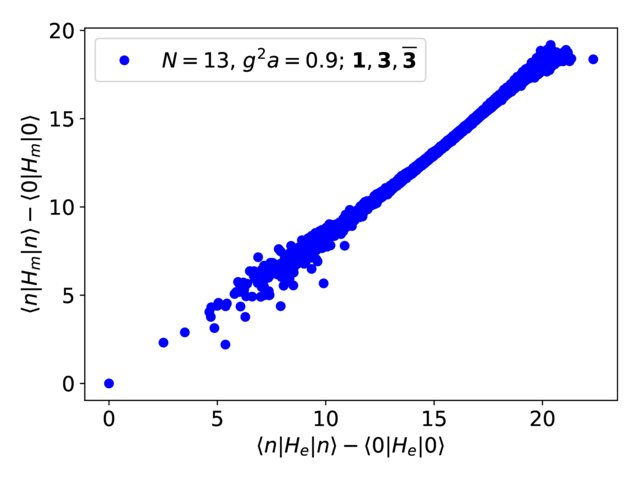}}
    \caption{Minimal truncation entanglement
    entropy vs. vacuum subtracted eigenenergies (top) and magnetic vs. electric energy (bottom)
    for a $N=12$ (left) and a $N=13$ (right) chain at a coupling
    of $ag^2=0.9$.}
    \label{fig:low EE}
\end{appendixplot}\par

\end{document}